\documentclass[11pt,a4paper]{article}
\usepackage[T1]{fontenc}
\usepackage{lmodern,microtype}
\usepackage[a4paper,margin=26mm]{geometry}
\usepackage{amsmath,amssymb,amsthm}
\usepackage{booktabs}
\usepackage{tikz}

\usetikzlibrary{arrows.meta,calc}

\definecolor{first}{HTML}{285E91}
\definecolor{last}{HTML}{28745B}
\definecolor{ink}{HTML}{283B4D}
\definecolor{warn}{HTML}{A65C20}
\tikzset{site/.style={circle,draw=ink,fill=white,minimum size=5.7mm,
                     inner sep=0pt,font=\small},
         token/.style={site,fill=ink,text=white},
         treeedge/.style={draw=ink!65,line width=.65pt},
         flow/.style={-{Stealth[length=2mm]},draw=ink!75,line width=.7pt},
         firstedge/.style={draw=first,line width=1.6pt},
         lastedge/.style={draw=last,line width=1.6pt},
         target/.style={circle,draw=last,densely dashed,minimum size=8.3mm,inner sep=0pt},
         crossout/.style={draw=warn,line width=1pt},
         every picture/.style={font=\small}}
\newcommand{\treecoords}{%
  \foreach \i in {1,...,7} {\coordinate (p\i) at ({\i-1},0);}
  \coordinate (p8) at (3,1.25);\coordinate (p9) at (4,1.25);
  \coordinate (p10) at (2,1.25);}
\newcommand{\treelines}{%
  \foreach \i/\j in {1/2,2/3,3/4,4/5,5/6,6/7,3/10,4/8,5/9}
    {\draw[treeedge] (p\i)--(p\j);}}
\newcommand{\treenodes}[1]{%
  \foreach \i in {1,...,10} {\node[site] at (p\i) {\(\i\)};}
  \foreach \i in {#1} {\node[token] at (p\i) {\(\i\)};}}
\newcommand{\slide}[2]{#1\!\to\!#2}
\newcommand{\ind}{\mathbf 1}
\newcommand{\dist}{\operatorname{dist}}
\usepackage[hidelinks]{hyperref}
\newtheorem{theorem}{Theorem}[section]
\newtheorem{lemma}[theorem]{Lemma}
\theoremstyle{definition}
\newtheorem{definition}[theorem]{Definition}

\hypersetup{
  pdftitle={An optimal algorithm for finding shortest token sliding sequences on trees},
  pdfauthor={Ali Abdul Sater, Amer E. Mouawad, Sara Najem}
}
\title{An optimal algorithm for finding \\ shortest token sliding sequences on trees}
\author{Ali Abdul Sater \quad Amer E. Mouawad \quad Sara Najem\\[.35em]
  \normalsize American University of Beirut, Lebanon}
\date{}

\begin{document}
\maketitle

\begin{abstract}
Given two independent sets of size \(k\) in an \(n\)-vertex tree, we seek
a shortest sequence of token slides transforming one set into the other
while preserving independence. Demaine et al.~\cite{demaine2015trees}
decide reachability in linear time and construct a sequence in quadratic
time. Sugimori~\cite{sugimori2019trees} computes the distance in \(O(n^2)\)
time and constructs a shortest sequence in \(O(n^5)\) time. We compute
the distance or determine that the target is unreachable in \(O(n)\) time.
When the target is reachable, we output a shortest sequence in 
\(O(n+L)\) time, where \(L\) is the length of a shortest sequence. The
construction time is linear in the input and output sizes and is optimal
in the worst case since even paths can require \(\Theta(n^2)\) slides.

\end{abstract}

\section{Introduction}\label{sec:introduction}

Let \(T\) be a tree on \(n\) vertices and let \(I\) and \(J\) be independent
sets of size \(k\). Initially, one token occupies each vertex of \(I\).
A slide moves a token to an adjacent unoccupied vertex, provided that the
occupied vertices remain independent. The tokens are indistinguishable.
We write \(\dist(I,J)\) for the minimum number of slides needed to transform
\(I\) into \(J\), or \(+\infty\) if no such sequence exists.

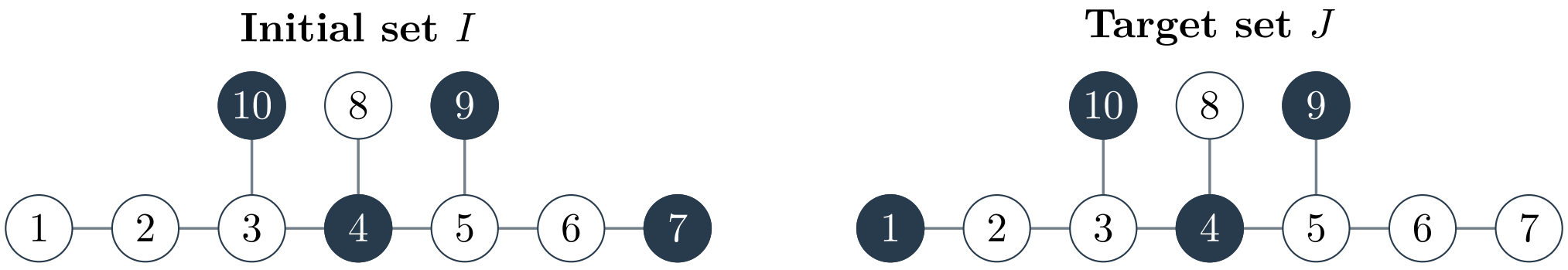
\begin{figure}[htbp]
  \centering
  \begin{tikzpicture}[x=.91cm,y=.84cm]
    \begin{scope}
      \treecoords\treelines\treenodes{4,7,9,10}
      \node[font=\small\bfseries] at (3,2.05) {Initial set \(I\)};
    \end{scope}
    \begin{scope}[shift={(8,0)}]
      \treecoords\treelines\treenodes{1,4,9,10}
      \node[font=\small\bfseries] at (3,2.05) {Target set \(J\)};
    \end{scope}
  \end{tikzpicture}
  \caption{Our running example. Filled vertices contain tokens. Moving from
  \(I\) to \(J\) requires at least six slides along the horizontal path,
  but additional slides are necessary to preserve independence.}
  \label{fig:example}
\end{figure}

Consider the tree in Figure~\ref{fig:example}, with \(I=\{4,7,9,10\}\) and
\(J=\{1,4,9,10\}\). Since the target replaces vertex \(7\) by vertex \(1\),
every sequence from \(I\) to \(J\) must make one more slide to the left than
to the right along each of the six edges of the horizontal path. However,
vertices \(4,9,10\) must be vacated to allow slides along this path and
must be occupied again at the end. A shortest sequence consists of fourteen
slides, including four along the edge joining \(4\) and \(8\), although
vertex \(8\) is empty in both \(I\) and \(J\). We use this example throughout
the paper.

On an \(n\)-vertex tree, Demaine et al.~\cite{demaine2015trees} decide
reachability in \(O(n)\) time and construct a legal sequence in \(O(n^2)\)
time. Shortest sequences can be constructed in \(O(n^2)\) time on
caterpillars~\cite{yamada2016caterpillar,yamada2021interval} and
spiders~\cite{hoang2019spiders}. For arbitrary trees,
Sugimori~\cite{sugimori2019trees} computes the distance in \(O(n^2)\) time
and constructs a shortest sequence in \(O(n^5)\) time. We improve these
bounds:

\begin{theorem}\label{thm:main}
Given two independent sets \(I\) and \(J\) of size \(k\) in an \(n\)-vertex
tree, we can compute \(\dist(I,J)\) in \(O(n)\) time. If \(\dist(I,J)\) is
finite, we can output a shortest sequence in deterministic \(O(n+L)\) time,
where \(L=\dist(I,J)\).
\end{theorem}

The construction time is linear in the input and output sizes. Since
reachable instances on trees have \(L=O(n^2)\)~\cite{demaine2015trees}, the
worst-case running time is \(O(n^2)\). This is optimal in the worst case,
as even paths can require \(\Theta(n^2)\) slides~\cite{demaine2015trees}.
We assume that the input tree is given by adjacency lists and output
sequences as lists of slides.

\paragraph{Idea of the proof.}
Deleting an edge splits a tree into two components. If one component
contains three more target vertices than initial tokens, every sequence
must make three more slides into that component than out of it. Thus,
the net flow along each edge is fixed by \(I\) and \(J\). We call slides
against the net flow backward slides, choosing either direction as the
backward direction when the net flow is zero. Finding a shortest sequence
is equivalent to minimizing the total number of backward slides. Pairs of
opposite slides have been studied by Hoang et al.~\cite{hoang2019spiders}
for spiders and by Yamada and Uehara~\cite{yamada2016caterpillar,yamada2021interval}
for caterpillars.

The edges of the first slides out of initially occupied vertices that
are vacated form a matching. Similarly, the edges of the last slides into
target vertices that are entered form a second matching. Each such slide
is the first or last slide, respectively, at both of its endpoints.
These matchings must satisfy a local admissibility condition: vertices
whose tokens never move, and their neighbors, cannot participate in
a slide.

Given an admissible pair of matchings, we first construct a shortest
list of slides along each edge in isolation, subject to its net flow
and the first and last slides determined by the matchings. Two local
modifications account for interactions with other edges at the endpoints.
We prove that the combined length of the resulting edge lists is no
greater than the length of any legal sequence inducing those matchings.

To prove the converse, we interleave the lists along the edges incident
to each vertex to obtain a list of all slides involving that vertex.
These vertex lists alternate between incoming and outgoing slides,
and the lists at adjacent vertices admit a common ordering that
preserves independence at the two endpoints. The tree structure allows
us to combine these local orderings into a single legal sequence.
Together, the two directions give an exact characterization of the
distance. They also imply that every shortest sequence contains at most
two backward slides along each edge and at most $2k$ backward slides
in total.

The admissibility conditions and the edge costs depend only on local
information. We therefore use monadic second-order
optimization~\cite{arnborg1991easy} to find minimizing matchings in
linear time. Given these matchings, we represent the vertex lists
compactly and use a recursive algorithm to output a shortest sequence
without explicitly constructing the lists or their local orderings.

Sugimori~\cite{sugimori2019trees} also uses first and last slides to
determine edge costs and minimizes their sum by tree dynamic programming.
The shortest-sequence construction in~\cite{sugimori2019trees} relies on
repeated distance computations, whereas the algorithm presented here
constructs a shortest sequence directly from the minimizing matchings.

\paragraph{Related work.}
Token sliding arose in the work of Hearn and Demaine on constraint
logic~\cite{hearn2005sliding} and of Ito et al.\ on combinatorial
reconfiguration~\cite{ito2011complexity}. Surveys and introductions cover
reachability, distance, and parameterized
complexity~\cite{vandenheuvel2013change,nishimura2018intro,ito2022invitation,nishimura2024reasons,bousquet2024survey}.
For independent sets, reachability is PSPACE-complete on perfect,
bipartite, and split graphs~\cite{kaminski2012reconfiguration,lokshtanov2019bipartite,belmonte2021split},
and polynomial-time solvable on claw-free, interval, bipartite permutation,
and block graphs~\cite{bonsma2014clawfree,bonamy2017chordal,foxepstein2015permutation,francis2025block}.

For shortest sequences, polynomial-time algorithms are known on graphs
with no induced four-vertex path~\cite{kaminski2012reconfiguration} and
on proper interval and trivially perfect graphs~\cite{yamada2021interval}.
On interval graphs, reachable pairs admit sequences of \(O(kn^2)\) slides,
and some require \(\Omega(k^2n)\) slides~\cite{brianski2021interval}.
If each edge of a tree has one direction and slides must follow it, all
sequences between the same two sets have the same length. Ito et
al.~\cite{ito2026directed} construct a shortest sequence on such a tree
in quadratic time.

\section{Characterization of shortest sequences}\label{sec:matchings}

In what follows, we fix a tree \(T\) on \(n\) vertices and two independent
sets \(I,J\) of size \(k\), unless stated otherwise. We do not assume
that \(J\) is reachable from \(I\). We write \(uv\) for an edge and
\(\slide uv\) for a slide from \(u\) to \(v\).

\subsection{Net flows}\label{sec:flows}

\begin{definition}[Net flow]\label{def:flow}
For an edge \(uv\), let \(C\) be the component of \(T-uv\) containing
\(v\). The net flow from \(u\) to \(v\) is
\[
  f(u,v)=|J\cap V(C)|-|I\cap V(C)|.
\]
\end{definition}

Since \(|I|=|J|\), we have \(f(v,u)=-f(u,v)\). For each edge \(e=uv\), let
\[
  f_e=|f(u,v)|.
\]
The direction of positive net flow is called the \emph{forward direction},
and the opposite direction is called the \emph{backward direction}.
If \(f_e=0\), we choose either direction as forward. These choices remain
fixed throughout.

In every legal sequence from \(I\) to \(J\), the number of slides from
\(u\) to \(v\) minus the number from \(v\) to \(u\) equals \(f(u,v)\),
since this difference is precisely the change in the number of tokens in
\(C\).

Thus, if a legal sequence \(S\) contains \(q_e\) backward slides along edge
\(e\), it contains \(f_e+q_e\) forward slides. Consequently,
\begin{equation}\label{eq:length}
  |S|=\sum_{e\in E(T)} f_e+2\sum_{e\in E(T)}q_e.
\end{equation}
Since the first sum is independent of \(S\), finding a shortest sequence
is equivalent to minimizing the total number of backward slides.

Summing the net flows from a vertex \(v\) to its neighbors gives the
number of slides out of \(v\) minus the number of slides into \(v\) in any
legal sequence from \(I\) to \(J\). This difference must be one if \(v\)
is initially occupied and finally empty, minus one if \(v\) is initially
empty and finally occupied, and zero otherwise.

More generally, whether or not \(J\) is reachable from \(I\), we have
\begin{equation}\label{eq:conservation}
  \sum_{w\sim v} f(v,w)=\ind_I(v)-\ind_J(v),
\end{equation}
where \(\ind_A\) denotes the indicator function of a vertex set \(A\).
Indeed, the components of \(T-v\) partition \(V(T)\setminus\{v\}\), and hence
\[
\begin{aligned}
  \sum_{w\sim v} f(v,w)
    &=|J\setminus\{v\}|-|I\setminus\{v\}|\\
    &=\ind_I(v)-\ind_J(v).
\end{aligned}
\]

In the running example, \(f(i+1,i)=1\) for \(i=1,\ldots,6\), and the three
remaining edges have zero net flow.

\subsection{First and last matchings}\label{sec:firstlast}

Until an initially occupied vertex is vacated, none of its neighbors can
be occupied. Similarly, after the last slide into a target vertex, none
of its neighbors can be occupied. We use two matchings to record the
first slides out of initially occupied vertices and the last slides into
target vertices.

\begin{definition}[First and last matchings]\label{def:matchings}
Let \(M\) and \(N\) be matchings in \(T\) such that every edge of \(M\)
has an endpoint in \(I\) and every edge of \(N\) has an endpoint in \(J\).
We call \(M\) the \emph{first matching} and \(N\) the \emph{last matching}.
For each edge \(uv\in M\) with \(u\in I\), the required first slide along
that edge is \(\slide uv\). For each edge \(uv\in N\) with \(v\in J\),
the required last slide along that edge is \(\slide uv\).
\end{definition}

Since \(I\) and \(J\) are independent, these slides are uniquely determined.

For a matching $M$, write $V(M)$ for the set of vertices covered by $M$.
Given a pair $(M,N)$ of first and last matchings, let
\[
  F(M,N)=(I\setminus V(M))\cup(J\setminus V(N)).
\]
In any legal sequence inducing these matchings, every vertex in $F(M,N)$
must remain occupied throughout: an initially occupied vertex not covered
by $M$ is never vacated, and a target vertex not covered by $N$ is never
entered. Consequently, neither these vertices nor their neighbors can
participate in a slide.

On the other hand, an edge with nonzero net flow must be used, as must
every edge in either matching. The admissibility condition expresses
exactly the necessary compatibility between these two requirements.
We distinguish edges that the matchings and net flows force us to use
from edges that a particular legal sequence actually uses.

\begin{definition}[Required and used edges; admissibility]\label{def:admissible}
For the fixed instance \((T,I,J)\), an edge \(e\) is \emph{required}
by a pair \((M,N)\) of first and last matchings if
\[
  f_e>0 \quad\text{or}\quad e\in M\cup N.
\]
A vertex is required by \((M,N)\) if it is incident to a required edge.
An edge is \emph{used} by a legal sequence \(S\) if \(S\) contains a slide
along that edge. A vertex is used by \(S\) if it is incident to an edge
used by \(S\).

The pair \((M,N)\) is \emph{admissible} if, for every vertex in
$F(M,N)$, neither that vertex nor any of its neighbors is required by
\((M,N)\).
\end{definition}

For a legal sequence \(S\) from \(I\) to \(J\), let \(M(S)\) be the set
of edges of the first slides out of initially occupied vertices that are
vacated, and let \(N(S)\) be the set of edges of the last slides into
target vertices that receive a token during \(S\).

\begin{lemma}\label{lem:induced}
For every legal sequence \(S\) from \(I\) to \(J\), the sets \(M(S)\)
and \(N(S)\) are first and last matchings and form an admissible pair.
Each slide determined by \(M(S)\) is the first slide at both its endpoints
in \(S\), and each slide determined by \(N(S)\) is the last. Every edge
required by \((M(S),N(S))\) is used by \(S\).
\end{lemma}
\begin{proof}
The first slides out of initially occupied vertices have distinct
sources in \(I\) and, by independence of \(I\), destinations outside \(I\).
Two such slides cannot have the same destination: at the earlier slide,
the source of the later slide would still be occupied and adjacent to
that destination. Hence \(M(S)\) is a matching.

Consider a first slide \(\slide uv\) out of a vertex \(u\in I\). Until
this slide occurs, \(u\) is occupied and \(v\) must remain empty.
Therefore, \(\slide uv\) is the first slide at both endpoints.
Applying the same argument to the sequence obtained by undoing the slides
of \(S\) from \(J\) to \(I\) establishes the corresponding properties of
\(N(S)\).

Every edge required by \((M(S),N(S))\) is used by \(S\), either because
its net flow is nonzero (Definition~\ref{def:flow} and the slide counts
in~\eqref{eq:length}) or because it belongs to one of the two matchings.
A vertex in \(I\) not covered by \(M(S)\), or in \(J\) not covered by
\(N(S)\), remains occupied throughout \(S\). Thus, neither that vertex
nor any of its neighbors is used by \(S\), and consequently none is
required by \((M(S),N(S))\). By Definition~\ref{def:admissible}, the pair
is admissible.
\end{proof}

A legal sequence \(S\) from \(I\) to \(J\) may also use edges that are
not required by \((M(S),N(S))\).

In the running example, all horizontal edges have nonzero net flow.
Admissibility therefore requires vertices \(7,9,10\) to be covered by
\(M\) and vertices \(1,9,10\) to be covered by \(N\). Since these vertices
have degree one, their matching edges are uniquely determined. Vertex
\(4\) must also be covered by both matchings, but its neighbors \(3\)
and \(5\) are already covered in each matching. Thus, the unique
admissible pair is
\begin{equation}\label{eq:examplematchings}
\begin{aligned}
  M&=\{6\!-\!7,\,5\!-\!9,\,3\!-\!10,\,4\!-\!8\},\\
  N&=\{1\!-\!2,\,5\!-\!9,\,3\!-\!10,\,4\!-\!8\}.
\end{aligned}
\end{equation}
Indeed, every vertex in \(I\) is covered by \(M\) and every vertex in
\(J\) is covered by \(N\), so the pair is admissible.

\subsection{Lists of slides along edges}\label{sec:edges}

Given a legal sequence $S$ from $I$ to $J$ and an edge $e$, let $S_e$
denote the list obtained from $S$ by retaining only the slides along
$e$, in their original order. Then
\[
  |S|=\sum_{e\in E(T)}|S_e|,
\]
and $S_e$ contains $f_e$ more forward slides than backward slides.
By Lemma~\ref{lem:induced}, the matching $M(S)$ determines the first
slide of $S_e$ if $e\in M(S)$, and $N(S)$ determines its last slide
if $e\in N(S)$.

Our objective is to reverse this process. Given an admissible pair
$(M,N)$, we wish to construct an edge list directly from the net flow
and the matchings, without knowing a legal sequence in advance. An edge
list specifies the relative order of slides along one edge; it need not
be executable in isolation, since slides along other edges may occur
between its consecutive entries. We first minimize the length of each
edge list independently, and then account for interactions between
incident edges.

\paragraph{Construction of preliminary edge lists.}
The following construction is defined for any pair $(M,N)$ of first
and last matchings, whether or not it is admissible. Fix an edge $e=uv$,
with its endpoints named so that $\slide uv$ is its forward direction.
We represent a forward slide by $+$, a backward slide by $-$, and the
empty list by $\varepsilon$. Juxtaposition denotes concatenation, read
from left to right, and $+^t$ and $-^t$ denote lists of $t$ copies of the
respective slide, for nonnegative integers $t$.

The first matching determines an initial list $A_e$ of at most one
slide, and the last matching determines a final list $B_e$ of at most
one slide, as follows:
\[
A_e=\begin{cases}
  +, & e\in M\text{ and }u\in I,\\
  -, & e\in M\text{ and }v\in I,\\
  \varepsilon, & e\notin M,
\end{cases}
\qquad
B_e=\begin{cases}
  +, & e\in N\text{ and }v\in J,\\
  -, & e\in N\text{ and }u\in J,\\
  \varepsilon, & e\notin N.
\end{cases}
\]
These cases are unambiguous by Definition~\ref{def:matchings} and the
independence of $I$ and $J$. In this preliminary construction, when both
lists are nonempty, their slides are treated as distinct occurrences,
even if they have the same direction.

Let $a_e$ and $b_e$ denote the numbers of forward and backward slides,
respectively, in $A_eB_e$. These two lists contribute $a_e-b_e$ to the
net flow, so the remaining net flow is
\[
  r_e=f_e-a_e+b_e.
\]
We construct a middle list $W_e$ consisting of $|r_e|$ slides in the
direction needed to supply this remaining flow. The preliminary edge
list is the concatenation
\begin{equation}\label{eq:preliminary}
  \tau_e=A_eW_eB_e,\qquad
  W_e=\begin{cases}
    +^{r_e}, & r_e>0,\\
    \varepsilon, & r_e=0,\\
    -^{-r_e}, & r_e<0.
  \end{cases}
\end{equation}
Thus we first place the slide determined by $M$, if any, then all the
slides needed to complete the net flow, and finally the slide determined
by $N$, if any.

For example, consider the matchings in~\eqref{eq:examplematchings}.
Along edge $6$--$7$, the first matching requires the forward slide
$\slide76$, the last matching imposes no requirement, and the net flow
is one. Hence $A_e=+$, $B_e=\varepsilon$, $r_e=0$, and
$\tau_{6,7}=(\slide76)$. Along edge $4$--$8$, the first and last
matchings require opposite slides, and the net flow is zero. Hence
$a_e=b_e=1$, $r_e=0$, and $\tau_{4,8}=(\slide48,\slide84)$,
independently of the chosen forward direction on this edge.

\begin{lemma}\label{lem:count}
Let $(M,N)$ be a pair of first and last matchings and let $e$ be an edge.
The preliminary list $\tau_e$ constructed in~\eqref{eq:preliminary}
has net flow $f_e$ and is the unique shortest list of the form
$A_eWB_e$ with this net flow, where $W$ is any (possibly empty) list
of slides along $e$.

The number of backward slides in $\tau_e$ is
\[
  \max\{b_e,a_e-f_e\}\leq a_e+b_e,
\]
and hence is at most the number of matchings containing $e$.
Furthermore, $\tau_e$ has the form
\begin{equation}\label{eq:order}
  P\,+^{f_e}\,R,\qquad P,R\in\{\varepsilon,+-,-+\}.
\end{equation}
\end{lemma}
\begin{proof}
By construction, $W_e$ contributes net flow $r_e$, so $\tau_e$ has
net flow $f_e$. In any list $A_eWB_e$ with this net flow, $W$ must
contribute $r_e$. Thus $W$ contains at least $|r_e|$ slides, with equality
if and only if every slide in $W$ has the direction of the remaining
flow (or $W$ is empty when $r_e=0$). In particular, equality holds only
for $W=W_e$, proving minimality and uniqueness.

The number of backward slides in $\tau_e$ is
\[
  b_e+\max\{0,-r_e\}=\max\{b_e,a_e-f_e\}\leq a_e+b_e.
\]
Since each matching contributes at most one slide, $a_e+b_e$ equals
the number of matchings containing $e$.

It remains to prove~\eqref{eq:order}. If $r_e\geq0$, every backward
slide is at one of the two ends of the list. Since $f_e\geq0$,
there are at least as many forward slides as backward slides. If
there is one backward slide, it can be paired with its adjacent
forward slide; if there are two, the first two and last two entries
form disjoint pairs of opposite slides. Removing these pairs leaves
exactly $f_e$ forward slides.

If $r_e<0$, then $a_e>b_e+f_e$. Since $a_e+b_e\leq2$, we have
$b_e=0$. If $a_e=1$, then $f_e=0$ and $\tau_e$ is either $+-$ or
$-+$. If $a_e=2$, then $f_e\in\{0,1\}$, and $\tau_e$ is either
$(+-)(-+)$ or $(+-)+$, respectively. In every case it has the form
in~\eqref{eq:order}.
\end{proof}

\paragraph{From preliminary to final edge lists.}
The construction above enforces the two matching requirements only
along the edge itself. However, Lemma~\ref{lem:induced} says that
these slides must also be first and last at both of their endpoints.
We account for this stronger requirement by modifying the preliminary
list in two situations. In both, the edge $uv$ belongs to $M\cap N$,
with its endpoints named so that $u\in I$.

\emph{A single slide serving both matchings.}
Suppose $v\in J$ and neither endpoint has another required edge.
Independence and~\eqref{eq:conservation} give $f(u,v)=1$.
Both matchings require $\slide uv$, and the preliminary construction
therefore gives $(\slide uv,\slide vu,\slide uv)$. However, because
we intend to use only required edges, no other slide needs to involve
either endpoint. A single slide $\slide uv$ suffices to meet both
matching requirements and the net flow.

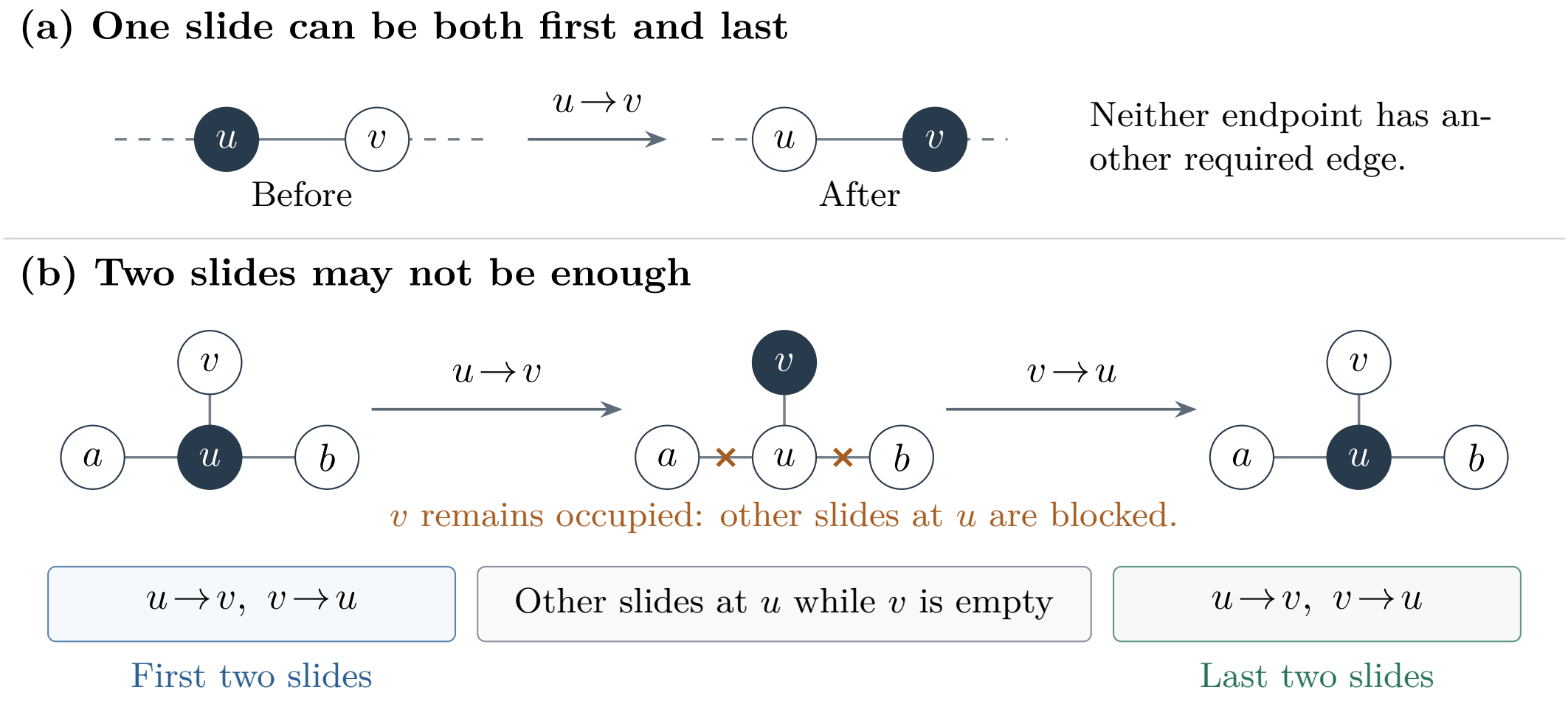
\begin{figure}[htbp]
\centering
\begin{tikzpicture}[x=1cm,y=1cm]
  \node[anchor=west,font=\small\bfseries] at (0,4.96) {(a) One slide can be both first and last};
  \begin{scope}[shift={(2,3.97)}]
    \draw[treeedge] (0,0)--(1.35,0);
    \draw[treeedge,dashed] (-1,0)--(0,0) (1.35,0)--(2.35,0);
    \node[token] at (0,0) {$u$};\node[site] at (1.35,0) {$v$};
    \node[font=\footnotesize] at (.675,-.49) {Before};
  \end{scope}
  \begin{scope}[shift={(7.0,3.97)}]
    \draw[treeedge] (0,0)--(1.35,0);
    \draw[treeedge,dashed] (-.65,0)--(0,0) (1.35,0)--(2.0,0);
    \node[site] at (0,0) {$u$};\node[token] at (1.35,0) {$v$};
    \node[font=\footnotesize] at (.675,-.49) {After};
  \end{scope}
  \draw[flow] (4.7,3.97)--(5.95,3.97) node[midway,above=3pt] {$\slide uv$};
  \node[align=left,anchor=west,text width=4.15cm,font=\footnotesize] at (9.6,3.97)
    {Neither endpoint has another required edge.};
  \draw[ink!25] (0,3.08)--(14,3.08);
  \node[anchor=west,font=\small\bfseries] at (0,2.75) {(b) Two slides may not be enough};
  \foreach \x/\which in {1.85/0,7/1,12.15/0}{
    \begin{scope}[shift={(\x,1.12)}]
      \draw[treeedge] (-1.05,0)--(0,0)--(1.05,0) (0,0)--(0,.85);
      \node[site] at (-1.05,0) {$a$};\node[site] at (1.05,0) {$b$};
      \ifnum\which=0
        \node[token] at (0,0) {$u$};\node[site] at (0,.85) {$v$};
      \else
        \node[site] at (0,0) {$u$};\node[token] at (0,.85) {$v$};
        \foreach \xpos in {-.525,.525}{
          \draw[crossout] (\xpos-.075,-.075)--(\xpos+.075,.075)
             (\xpos-.075,.075)--(\xpos+.075,-.075);}
      \fi
    \end{scope}}
  \draw[flow] (3.3,1.55)--(5.55,1.55) node[midway,above=3pt] {$\slide uv$};
  \draw[flow] (8.45,1.55)--(10.7,1.55) node[midway,above=3pt] {$\slide vu$};
  \node[font=\footnotesize,text=warn] at (7,.58) {$v$ remains occupied: other slides at $u$ are blocked.};
  \draw[rounded corners=2pt,first!75,fill=first!4] (.4,-.53) rectangle (4.05,.14);
  \draw[rounded corners=2pt,ink!55,fill=ink!3] (4.25,-.53) rectangle (9.75,.14);
  \draw[rounded corners=2pt,last!75,fill=last!4] (9.95,-.53) rectangle (13.6,.14);
  \node[font=\small] at (2.225,-.195) {$\slide uv,\ \slide vu$};
  \node[font=\footnotesize] at (7,-.195) {Other slides at $u$ while $v$ is empty};
  \node[font=\small] at (11.775,-.195) {$\slide uv,\ \slide vu$};
  \node[font=\footnotesize,text=first] at (2.225,-.83) {First two slides};
  \node[font=\footnotesize,text=last] at (11.775,-.83) {Last two slides};
\end{tikzpicture}
\caption{The two exceptions for an edge in both matchings.
(a) When neither endpoint has another required edge and both matchings
require $\slide uv$, one slide suffices. Dashed edges are not required.
(b) When $u\in I\cap J$ and only $u$ has another required edge, two slides
along $uv$ would leave $v$ occupied between them, preventing other
slides at $u$. Four slides leave $v$ empty between the second and third
slides. The bottom row shows their order at $u$, not necessarily
consecutive slides in the full sequence.}
\label{fig:shared}
\end{figure}

\emph{Making room for other slides.}
Suppose instead that $u\in J$, that $u$ has another required edge,
and that $v$ does not. Then $v\notin I\cup J$ by independence, and
\eqref{eq:conservation} at $v$ gives $f(u,v)=0$. As in the example
of edge $4$--$8$ above, the preliminary list is $(\slide uv,\slide vu)$.
If only required edges are used, $v$ would remain occupied between
these two slides. Thus no other slide involving $u$ could take place
between its required first and last slides. We instead use two pairs
$(\slide uv,\slide vu)$, allowing other slides at $u$ to occur while
$v$ is empty between the two pairs (Figure~\ref{fig:shared}).

The following definition implements these two modifications. We will
show in Section~\ref{sec:proof} that no further changes are needed
to obtain lists that can be combined into a legal sequence, and that
these modifications preserve the lower bound on the total length.

\begin{definition}[Lists of slides along edges]\label{def:edges}
Fix an admissible pair $(M,N)$. For every edge $e$, construct its
preliminary list $\tau_e$ as in~\eqref{eq:preliminary}, interpreting its
signs as the corresponding directed slides. Define the final edge list
$\sigma_e=\tau_e$, except in the following two cases. In both cases,
$uv\in M\cap N$ and the endpoints are named so that $u\in I$.
\begin{enumerate}
\item\label{case:single} If \(v\in J\) and neither endpoint has another
  required edge, let
  \begin{equation}\label{eq:single}
    \sigma_{uv}=(\slide uv).
  \end{equation}
\item\label{case:four} If \(u\in J\), \(u\) has another required edge,
  and \(v\) does not, let
  \begin{equation}\label{eq:four}
    \sigma_{uv}=(\slide uv,\slide vu,\slide uv,\slide vu).
  \end{equation}
\end{enumerate}
Let \(\widehat q_e(M,N)\) denote the number of backward slides in
\(\sigma_e\). When the matchings are fixed, we write \(\widehat q_e\).
\end{definition}

\begin{lemma}\label{lem:edges}
For every admissible pair \((M,N)\), the lists of
Definition~\ref{def:edges} have the correct net flows, satisfy the
required first and last slides along their edges, and have
form~\eqref{eq:order}. Moreover:
\begin{itemize}
\item A list is nonempty if and only if its edge is required.
\item If one slide serves both matchings, it is the only slide involving
  either endpoint in the collection of lists.
\item Except in~\eqref{eq:four}, all slides other than the required first
  and last slides have the same direction along their edge.
\end{itemize}
The number \(\widehat q_e\) of backward slides along an edge \(e\) is at
most the number of matchings containing \(e\). Consequently,
\begin{equation}\label{eq:global}
  \widehat q_e\leq2,\qquad
  \sum_{e\in E(T)}\widehat q_e\leq |M|+|N|\leq2k.
\end{equation}
\end{lemma}
\begin{proof}
Outside the two exceptional cases, $\sigma_e=\tau_e=A_eW_eB_e$.
The first and last slide requirements follow from the definitions of
$A_e$ and $B_e$, and Lemma~\ref{lem:count} gives the correct net flow
and form~\eqref{eq:order}.

In case~\eqref{eq:single}, independence of \(I\) and \(J\) gives
\(u\in I\setminus J\) and \(v\in J\setminus I\). Since neither endpoint
has another required edge, all other incident edges have zero net flow.
By~\eqref{eq:conservation}, we have \(f(u,v)=1\).

In case~\eqref{eq:four}, we have \(u\in I\cap J\) and
\(v\notin I\cup J\). Since \(v\) has no other required edge,
\eqref{eq:conservation} gives \(f(u,v)=0\).

Thus, both lists have the correct net flows, satisfy the required first
and last slides, and have form~\eqref{eq:order}.

If an edge belongs to neither matching, then $A_e=B_e=\varepsilon$
and $r_e=f_e$, so $\sigma_e$ consists of $f_e$ forward slides. Every edge belonging to a matching has
at least one slide. Hence a list is nonempty if and only if its edge is
required. In particular, when~\eqref{eq:single} applies, no other list
contains a slide involving either endpoint.

Except in~\eqref{eq:four}, the slides other than the required first
and last slides either form the one-directional middle list $W_e$ or
are absent.

By Lemma~\ref{lem:count}, the number of backward slides along an edge
is at most the number of matchings containing it, except possibly
in~\eqref{eq:single} and~\eqref{eq:four}. The list in~\eqref{eq:single}
contains no backward slide, and the list in~\eqref{eq:four} contains
two backward slides on an edge belonging to both matchings. The bound
therefore holds in every case.

Summing over the edges establishes~\eqref{eq:global}, since each
matching contains at most \(k\) edges.
\end{proof}

In the running example, the admissible pair in~\eqref{eq:examplematchings}
gives one slide to the left along each horizontal edge. The lists along
the remaining edges are
\[
\begin{aligned}
  \sigma_{3,10}&=(\slide{10}3,\ \slide3{10}),\\
  \sigma_{5,9}&=(\slide95,\ \slide59),\\
  \sigma_{4,8}&=(\slide48,\ \slide84,\ \slide48,\ \slide84).
\end{aligned}
\]
The lists contain four backward slides in total and have combined length
\[
  6+2(1+1+2)=14.
\]

\begin{theorem}\label{thm:distance}
Let \(\widehat q_e(M,N)\) be as in Definition~\ref{def:edges}. Then
\begin{equation}\label{eq:distance}
  \dist(I,J)=\sum_{e\in E(T)}f_e+
  2\min_{\substack{(M,N)\\\text{admissible}}}
    \sum_{e\in E(T)}\widehat q_e(M,N),
\end{equation}
where the minimum of an empty family is \(+\infty\).
Furthermore, in every shortest sequence from \(I\) to \(J\), the list of
slides along each edge has form~\eqref{eq:order}. In particular, every
shortest sequence contains at most two backward slides along each edge
and at most \(2k\) backward slides in total.
\end{theorem}

To prove Theorem~\ref{thm:distance}, we first show that every legal sequence
has length at least the right-hand side of~\eqref{eq:distance}. We then show
that, for every admissible pair, the lists of Definition~\ref{def:edges}
can be combined into a legal sequence.

\section{Proof of the characterization}\label{sec:proof}

\subsection{Lower bound}\label{sec:lower}

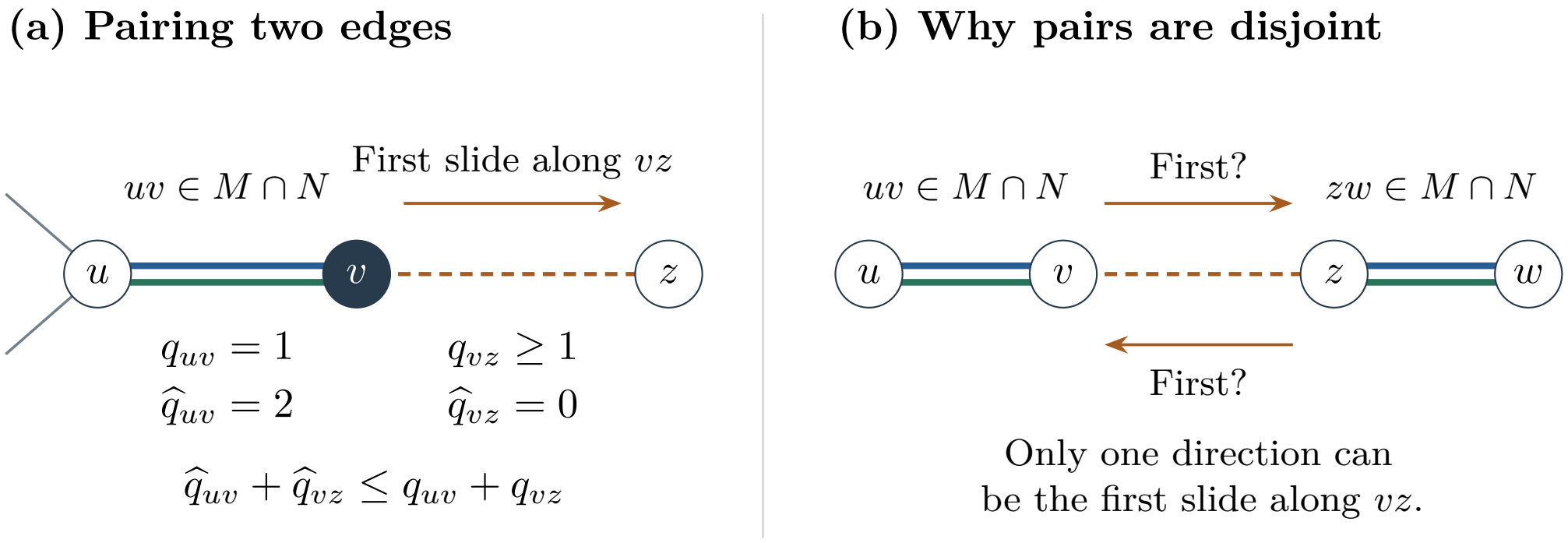
\begin{figure}[htbp]
\centering
\begin{tikzpicture}[x=1cm,y=1cm]
  \node[anchor=west,font=\small\bfseries] at (0,2.60) {(a) Pairing two edges};
  \coordinate (u) at (.9,.52);\coordinate (v) at (3.1,.52);
  \coordinate (z) at (5.75,.52);
  \draw[treeedge] (u)--(.12,1.2) (u)--(.12,-.16);
  \draw[firstedge] ([yshift=2pt]u)--([yshift=2pt]v);
  \draw[lastedge] ([yshift=-2pt]u)--([yshift=-2pt]v);
  \draw[draw=warn,densely dashed,line width=1pt] (v)--(z);
  \node[font=\footnotesize] at (2,1.26) {$uv\in M\cap N$};
  \draw[flow,draw=warn] (3.5,1.12)--(5.35,1.12)
    node[midway,above=2pt,font=\footnotesize] {First slide along $vz$};
  \node[site] at (u) {$u$};\node[token] at (v) {$v$};\node[site] at (z) {$z$};
  \node[align=center,font=\small] at (2,-.37)
    {$q_{uv}=1$\\[2pt]$\widehat q_{uv}=2$};
  \node[align=center,font=\small] at (4.425,-.37)
    {$q_{vz}\geq1$\\[2pt]$\widehat q_{vz}=0$};
  \node[font=\small] at (3.25,-1.28)
     {$\widehat q_{uv}+\widehat q_{vz}\leq q_{uv}+q_{vz}$};
  \draw[ink!25] (6.55,-1.72)--(6.55,2.73);
  \begin{scope}[shift={(7.05,0)}]
    \node[anchor=west,font=\small\bfseries] at (0,2.60) {(b) Why pairs are disjoint};
    \coordinate (u) at (.40,.52);\coordinate (v) at (2.05,.52);
    \coordinate (z) at (4.35,.52);\coordinate (w) at (6.0,.52);
    \draw[firstedge] ([yshift=2pt]u)--([yshift=2pt]v);
    \draw[lastedge] ([yshift=-2pt]u)--([yshift=-2pt]v);
    \draw[firstedge] ([yshift=2pt]z)--([yshift=2pt]w);
    \draw[lastedge] ([yshift=-2pt]z)--([yshift=-2pt]w);
    \draw[draw=warn,densely dashed,line width=1pt] (v)--(z);
    \node[font=\footnotesize] at (1.225,1.26) {$uv\in M\cap N$};
    \node[font=\footnotesize] at (5.175,1.26) {$zw\in M\cap N$};
    \draw[flow,draw=warn] (2.4,1.12)--(4.0,1.12)
       node[midway,above=2pt,font=\footnotesize] {First?};
    \draw[flow,draw=warn] (4.0,-.08)--(2.4,-.08)
       node[midway,below=2pt,font=\footnotesize] {First?};
    \node[site] at (u) {$u$};\node[site] at (v) {$v$};
    \node[site] at (z) {$z$};\node[site] at (w) {$w$};
    \node[align=center,font=\footnotesize,text width=6.25cm] at (3.2,-1.22)
       {Only one direction can be the first slide along $vz$.};
  \end{scope}
\end{tikzpicture}
\caption{(a) In case~\eqref{eq:four}, a sequence with only two slides along \(uv\) must move the
 token away from \(v\) along an edge \(vz\) that is not required (dashed).
 Since \(f_{vz}=0\), this gives at least one backward slide along \(vz\),
 compensating for the difference on \(uv\). (b) Pairing both \(uv\) and
 \(zw\) with \(vz\) would require opposite directions for its first slide.
 The other required edges at \(u\) and \(w\) are omitted in (b).
 Double lines denote edges belonging to both matchings.}
\label{fig:pairs}
\end{figure}

Fix a legal sequence $S$ and its induced matchings $(M,N)$.
For each edge $e$, we compare the actual edge list $S_e$ with the
constructed list $\sigma_e$. Ordinarily $\sigma_e=\tau_e$, so
Lemma~\ref{lem:count} provides a local lower bound. In the single-slide
case the net flow alone provides the lower bound. The difficulty in
comparing the lists is the four-slide case
in~\eqref{eq:four}. A sequence may contain only two slides along such an
edge \(uv\) by moving the token from \(v\) to another vertex \(z\).
The edge \(vz\) is not required by the matchings and has zero net flow,
so using it entails at least one backward slide. Thus, although the
comparison may fail on \(uv\) alone, it holds when we consider the two
edges together (Figure~\ref{fig:pairs}(a)). The key is to show that the
pairs obtained in this way are disjoint.

\begin{lemma}\label{lem:lower}
Let \(S\) be a legal sequence from \(I\) to \(J\), with \(q_e\) backward
slides along each edge \(e\), and let \(M=M(S)\) and \(N=N(S)\). Then
\begin{equation}\label{eq:lower}
  \sum_{e\in E(T)}\widehat q_e(M,N)\leq\sum_{e\in E(T)}q_e.
\end{equation}
If equality holds, the list of slides along every edge in \(S\) has
form~\eqref{eq:order}.
\end{lemma}
\begin{proof}
By Lemma~\ref{lem:induced}, the pair \((M,N)\) is admissible and every
required edge is used by \(S\).

If the required first and last slides along an edge coincide in \(S\),
Lemma~\ref{lem:induced} implies that neither endpoint has any other
slide in \(S\). Hence neither endpoint has another required edge, and
Definition~\ref{def:edges} gives the single-slide list~\eqref{eq:single}.

For an edge $e$ in neither exceptional case, the first and last
slides recorded by $M$ and $N$, if both exist, are therefore distinct
occurrences in $S_e$. In the notation of~\eqref{eq:preliminary}, the
list $S_e$ has the form $A_eWB_e$ for some (possibly empty) list $W$
of slides along $e$. Since $S_e$ has net flow $f_e$, Lemma~\ref{lem:count}
gives $|\sigma_e|=|\tau_e|\leq |S_e|$. Both lists have the same net
flow, so this is equivalent to $\widehat q_e\leq q_e$.
In case~\eqref{eq:single}, we also have $\widehat q_e\leq q_e$, since
$\widehat q_e=0$. Thus the inequality holds on every edge except
possibly those in case~\eqref{eq:four}.

Suppose now that \(\widehat q_{uv}>q_{uv}\). By Definition~\ref{def:edges},
this is possible only when \(uv\in M\cap N\), \(u\in I\cap J\), and
\(u\) has another required edge while \(v\) does not. In this case,
\[
  \widehat q_{uv}=2,\qquad q_{uv}=1.
\]
Indeed, the net flow is zero and \(S\) must contain both required
slides \(\slide uv\) and \(\slide vu\).

These are the only two slides along \(uv\) in \(S\). By
Lemma~\ref{lem:induced}, they are the first and last slides at both
endpoints. Since \(u\) has another required edge, there must be another
slide involving \(u\) between them. But such a slide cannot occur
while \(v\) is occupied.

Consequently, the next slide at \(v\) after \(\slide uv\) must be a
slide \(\slide vz\) along another edge. Since \(uv\) is the only
required edge at \(v\), the edge \(vz\) is not required. Thus,
\[
  \widehat q_{vz}=0,\qquad q_{vz}\geq1,
\]
where the first equality follows from Lemma~\ref{lem:edges} and the
second inequality follows because \(vz\) has zero net flow and is used
by \(S\). Pair \(uv\) with \(vz\). We obtain
\begin{equation}\label{eq:pair}
  \widehat q_{uv}+\widehat q_{vz}=2\leq q_{uv}+q_{vz}.
\end{equation}

We claim that the pairs obtained in this way are disjoint. Since
\(M\) and \(N\) are matchings, at most one edge in \(M\cap N\) is
incident to any vertex. Thus, if two edges were paired with the same
edge \(vz\), one would be incident to \(v\) and the other to \(z\).

However, pairing an edge at \(v\) with \(vz\) requires the first slide
along \(vz\) to be \(\slide vz\): no slide at \(v\) precedes \(\slide uv\),
and \(\slide vz\) is the next slide at \(v\). Similarly, pairing an edge
at \(z\) with \(vz\) requires its first slide to be \(\slide zv\).
Both cannot hold (Figure~\ref{fig:pairs}(b)). Moreover, every pair
consists of an edge in both matchings and an edge that is not required.

The pairs are therefore disjoint. Summing~\eqref{eq:pair} over these
pairs and \(\widehat q_e\leq q_e\) over the remaining edges
proves~\eqref{eq:lower}.

\medskip
\noindent\emph{Equality.} Suppose equality holds in~\eqref{eq:lower}.
Then equality holds for every pair and every remaining edge.

Both edges in each pair have zero net flow and exactly one backward
slide. Their lists in \(S\) therefore consist of two opposite slides
and have form~\eqref{eq:order}.

For every remaining edge, we have \(q_e=\widehat q_e\).
In case~\eqref{eq:single}, the net flow is one and \(q_e=0\), so the
list in \(S\) consists of a single slide. For an edge in neither
exceptional case, equality in the backward-slide count gives
$|S_e|=|\tau_e|$. Since $S_e$ has the form $A_eWB_e$, uniqueness in
Lemma~\ref{lem:count} implies $S_e=\tau_e$, and hence $S_e$ has
form~\eqref{eq:order}.

It remains to consider an edge \(uv\) in case~\eqref{eq:four} along
which \(S\) contains four slides. Its first and last slides are
\(\slide uv\) and \(\slide vu\), respectively. Since its net flow is
zero, the only possible nonalternating list is
\begin{equation}\label{eq:nonalternating}
  (\slide uv,\ \slide uv,\ \slide vu,\ \slide vu).
\end{equation}
Before the second slide \(\slide uv\), the token at \(v\) must leave
along another edge \(vz\). Choose the first such slide. As before,
\(vz\) is not required, its first slide is \(\slide vz\), and
\[
  \widehat q_{vz}=0<q_{vz}.
\]
The edge \(vz\) cannot be paired with an edge incident to \(z\), since
its first slide is \(\slide vz\). Nor can it be paired with an edge
incident to \(v\), since the only edge in both matchings incident to
\(v\) is \(uv\), for which \(q_{uv}=\widehat q_{uv}\).

Hence \(vz\) is an unpaired edge with strict inequality, contradicting
equality in~\eqref{eq:lower}. The four slides must therefore alternate,
and their list has form~\eqref{eq:order}.
\end{proof}

By~\eqref{eq:length} and Lemma~\ref{lem:lower}, every legal sequence
has length at least the right-hand side of~\eqref{eq:distance}.
For the other inequality in~\eqref{eq:distance}, it remains to show
that the lists of Definition~\ref{def:edges} can be combined into a legal sequence for
every admissible pair.

\subsection{Combining lists of slides on a tree}\label{sec:combining}

The edge lists of Definition~\ref{def:edges} determine the relative
order of slides along each edge, but not the relative order of slides
along distinct edges. For example, a slide along $uv$ and a slide along
$vw$ both involve $v$, but the two edge lists do not tell us which of
these slides should occur first at $v$.

To resolve this ambiguity, we seek a list $\sigma_v$ at every vertex
$v$, obtained by interleaving all incident edge lists while preserving
their individual orders. Each slide must appear in the lists at both
of its endpoints. The list at a vertex must be consistent with the
initial and final occupancies of that vertex. In addition, the lists
at two adjacent vertices must admit a common ordering in which the
vertices are never simultaneously occupied.

We first study these conditions for arbitrary families of vertex lists,
independently of how they were obtained. In Section~\ref{sec:vertices},
we return to the edge lists constructed from an admissible pair and
show how to choose the interleavings.

\begin{definition}[Vertex lists and compatible merges]\label{def:vertices}
A family of vertex lists consists of a list $\sigma_v$ of slides
involving $v$ for every vertex $v$ of $T$. A slide occurrence is
identified by its edge and its position in the list along that edge
(or by any unique identifier if the lists are given directly).
Repeated slides with the same direction along an edge are thus
distinct occurrences. Each occurrence appears exactly once in the
list at each of its endpoints and nowhere else.

A vertex list $\sigma_v$ is \emph{alternating} if, starting with occupancy
$\ind_I(v)$, each slide into $v$ occurs when $v$ is empty, each slide out
of $v$ occurs when $v$ is occupied, and the final occupancy is $\ind_J(v)$.

For adjacent vertices $u,v$, a \emph{compatible merge} of $\sigma_u$ and
$\sigma_v$ is a list containing all their slides, each exactly once,
that preserves both orders and never occupies both vertices
simultaneously, starting from their initial occupancies. A compatible
merge need only respect the occupancies of $u$ and $v$, not those of
other vertices.
\end{definition}

To determine whether two vertex lists admit a compatible merge, consider
adjacent vertices $u,v$ whose lists agree on the order of their common
slides. Let $c_1,\ldots,c_m$ be the common slide occurrences, namely
the slides along $uv$, in that order. There are unique decompositions
\[
\begin{aligned}
  \sigma_u&=U_0c_1U_1c_2\cdots c_mU_m,\\
  \sigma_v&=V_0c_1V_1c_2\cdots c_mV_m,
\end{aligned}
\]
where $U_i$ and $V_i$ contain no common slide. When $m=0$, there is
just one pair of lists, $U_0=\sigma_u$ and $V_0=\sigma_v$.

We refer to $(U_i,V_i)$ as the $i$th interval. A merge of the two
vertex lists is obtained by interleaving $U_i$ with $V_i$ for each
$i$, preserving their orders, and inserting each common slide $c_i$
once between the corresponding intervals. Within an interval, a slide
changes the occupancy of exactly one of the two vertices. The start
and end occupancies of each vertex are fixed by its own list. The only
obstruction to a compatible interleaving is that one vertex may remain
occupied throughout an interval in which the other must receive a token.

\begin{figure}[htbp]
  \centering
  \begin{tikzpicture}[x=1cm,y=1cm]
    \node[anchor=west,font=\small\bfseries] at (0,2.52) {(a) Obstruction};
    \node[anchor=west,font=\small\bfseries] at (6.4,2.52) {(b) A compatible merge of an interval};
    \draw[ink!25] (6.1,-.2)--(6.1,2.7);
    \begin{scope}[shift={(.65,0)}]
      \foreach \v/\y in {u/1.85,v/1.15}{
        \node[anchor=east] at (-.12,\y) {$\v$};
        \draw[ink!50,fill=ink!4] (0,\y-.20) rectangle (4.85,\y+.20);}
      \fill[ink] (0,1.65) rectangle (4.85,2.05);
      \fill[warn] (1.7,.95) rectangle (3.25,1.35);
      \draw[warn,densely dashed] (1.7,.87)--(1.7,2.13)
                               (3.25,.87)--(3.25,2.13);
      \node[font=\footnotesize,text=white] at (2.425,1.85) {Occupied throughout};
      \node[font=\footnotesize,text=white] at (2.475,1.15) {Visit};
      \node[font=\footnotesize,text=warn,align=center] at (2.425,.25)
        {The visit to $v$ is blocked.};
    \end{scope}
    \begin{scope}[shift={(7.05,0)}]
      \foreach \v/\y in {u/1.85,v/1.15}{
        \node[anchor=east] at (-.12,\y) {$\v$};
        \draw[ink!50,fill=ink!4] (0,\y-.20) rectangle (6.45,\y+.20);}
      \foreach \a/\b in {0/.65,2.2/3.1,5.8/6.45}{
        \fill[ink] (\a,1.65) rectangle (\b,2.05);}
      \foreach \a/\b in {1.0/1.9,3.4/4.3,4.6/5.5}{
        \fill[first] (\a,.95) rectangle (\b,1.35);}
      \draw[ink!45,densely dashed] (.65,.85)--(.65,2.13) (5.8,.85)--(5.8,2.13);
      \draw[ink!65] (.65,.74)--(.65,.59)--(5.8,.59)--(5.8,.74);
      \node[font=\footnotesize,align=center] at (3.225,.37)
        {Pairs of slides in and out};
      \node[font=\footnotesize,align=center] at (.38,-.08) {First out};
      \node[font=\footnotesize,align=center] at (6.02,-.08) {Last in};
    \end{scope}
  \end{tikzpicture}
  \caption{Merging the lists in an interval between common slides.
  Filled portions indicate occupancy. (a) If one endpoint remains
  occupied, the other cannot be visited. (b) After the first slide out
  of an occupied endpoint, pairs of slides in and out can be performed
  one at a time, with the final slide in performed last.}
  \label{fig:intervals}
\end{figure}
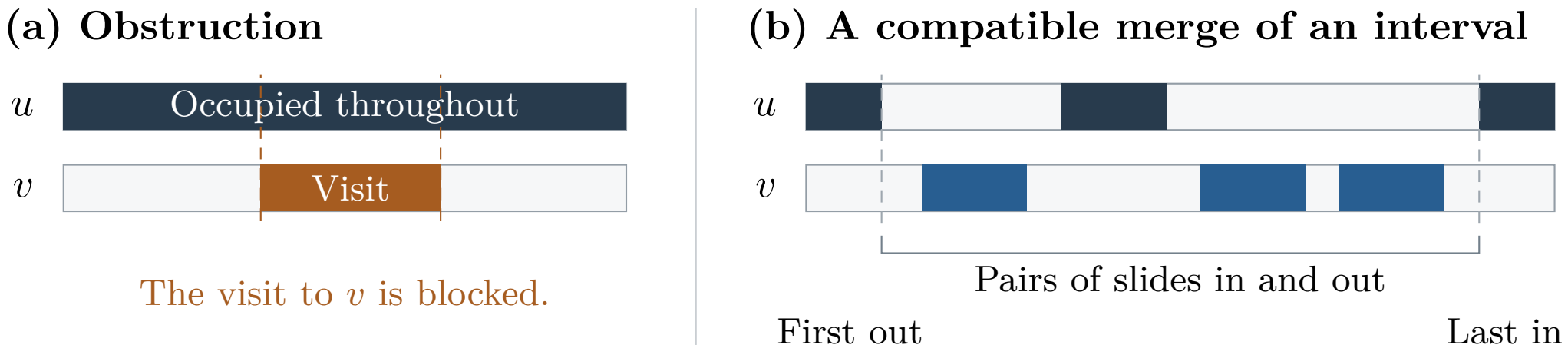

\begin{lemma}\label{lem:merge}
Let $u,v$ be adjacent vertices with alternating lists that agree on the
order of their common slides, and let $(U_i,V_i)$, $0\leq i\leq m$,
be their intervals as above. The lists admit a compatible merge if and
only if there is no interval in which either of the following occurs:
\begin{itemize}
\item $u$ is occupied at the start, $U_i$ is empty, and $V_i$ is nonempty;
\item $v$ is occupied at the start, $V_i$ is empty, and $U_i$ is nonempty.
\end{itemize}
\end{lemma}
\begin{proof}
At the beginning and end of each interval, at most one endpoint is
occupied. At the beginning and end of the lists, this follows from the
independence of $I$ and $J$. Immediately before and after a common slide,
it follows from the direction of that slide and the alternation of the
lists.

If one endpoint remains occupied throughout an interval, the other
endpoint cannot receive a token. Thus, the stated condition is necessary
(Figure~\ref{fig:intervals}(a)).

Conversely, suppose the condition holds. Consider an interval containing
at least one slide. If an endpoint is initially occupied, execute its
first slide out. Such a slide exists by the stated condition.

Both endpoints are now empty. The remaining slides at each endpoint
consist of successive pairs of slides into and out of that endpoint,
possibly followed by one slide into it. Execute these pairs one at a
time, preserving their order at each endpoint. Each pair starts and
ends with both endpoints empty. Finally, execute the remaining slide
into an endpoint, if any. There is at most one such slide because the
occupancies at the end of the interval are independent
(Figure~\ref{fig:intervals}(b)).

Intervals containing no slides require no action. If $D_i$ denotes
the interleaving of $U_i$ and $V_i$ obtained by the rule above, then
$D_0c_1D_1\cdots c_mD_m$ is a compatible merge of $\sigma_u$ and
$\sigma_v$.
\end{proof}

Although Lemma~\ref{lem:merge} concerns only two adjacent vertices, on a
tree we can combine compatible merges into a single list. The reason is
that, when adding a vertex to a connected subtree, it has exactly one
neighbor in that subtree. Hence, we only need to reconcile the two
lists through their common slides.

\begin{lemma}\label{lem:glue}
Suppose alternating vertex lists on a tree admit compatible merges at
every edge. For any choice of one compatible merge per edge, there
exists a legal sequence from $I$ to $J$ that preserves every chosen
merge and every vertex list.
\end{lemma}
\begin{proof}
Root the tree and start with the list at the root. Process the remaining
vertices in parent-before-child order.

Maintain a single list of all slides involving processed vertices that
preserves their vertex lists and the chosen merges on edges whose
endpoints have both been processed.

Suppose we add a vertex $w$ with parent $v$. Consider the current list
and the chosen compatible merge of $\sigma_v$ and $\sigma_w$.
Their common slides are exactly those of $\sigma_v$. Indeed, the
processed vertices form a connected subtree, and $v$ is the only
processed neighbor of $w$. Moreover, the two lists agree on the order
of these common slides.

We can therefore decompose the current list and the chosen merge into
intervals using the slides of $\sigma_v$ as common slides, just as in
Lemma~\ref{lem:merge}. For each interval, concatenate the subsequence
from the current list with the subsequence from the chosen merge;
these contain disjoint slide occurrences. Concatenate the resulting
intervals, inserting each common slide once. The new list preserves
both orders and hence maintains the required properties. No further
compatibility test is needed at this step, since the chosen merge
already enforces independence on $vw$.

After all vertices have been processed, every slide occurs exactly
once. Alternation ensures that each slide has an occupied source and
an empty destination, and compatibility ensures that the occupied
vertices remain independent. The final occupancies are those of $J$.
Thus, the resulting sequence is legal.
\end{proof}

By Lemma~\ref{lem:glue}, it now suffices to construct alternating vertex
lists that preserve the edge lists of Definition~\ref{def:edges} and
admit compatible merges at every edge.

\subsection{Constructing compatible vertex lists}\label{sec:vertices}

Fix an admissible pair $(M,N)$ and its final edge lists $\sigma_e$.
Our task is to choose an interleaving of the lists incident to each
vertex so that the resulting vertex lists are alternating and satisfy
Lemma~\ref{lem:merge} at every edge. By Lemma~\ref{lem:induced}, the
slides recorded by the two matchings must occur at the beginning or
end of both endpoint lists. We use these slides to fix the ends of
each vertex list before ordering its remaining slides.

There is one additional constraint. Suppose a required first slide
$\slide vu$ is followed along its edge by $\slide uv$. Between these
two slides, the token at $u$ may obstruct slides involving $v$. We
avoid this possible obstruction by placing the two slides consecutively
in the list at $v$, provided that the second slide is not already fixed
at the end of that list. We apply the symmetric rule when a required
last slide $\slide uv$ is preceded by $\slide vu$. These rules concern
consecutive entries in a vertex list, not necessarily consecutive
slides in the full sequence. In the four-slide case, we use the two
pairs at the ends of both endpoint lists to make room for the other
slides at the endpoint with other required edges.

We thus construct three lists at each vertex: an initial list $H_v$,
a final list $K_v$, and a middle list $C_v$ obtained by alternating
incoming and outgoing slides that have not been assigned to either
end. Their concatenation is the vertex list.

\begin{definition}[Construction of vertex lists]\label{def:vertex-construction}
Fix an order of the edges incident to each vertex, and identify every
slide occurrence by its edge and its position in the final edge list.
For every vertex $v$, construct $H_v,K_v,C_v$ as follows.

\begin{enumerate}
\item\label{step:ends} \textbf{Initial and final lists.}
Initially set $H_v=K_v=\varepsilon$. If $v$ is covered by $M$, let
$H_v$ consist of the first slide on its incident matching edge.
If $v$ is covered by $N$, let $K_v$ consist of the last slide on its
incident matching edge. There is at most one such edge in each
matching. Modify these initial choices in the following two cases:
\begin{itemize}
\item If $v$ is an endpoint of an edge in case~\eqref{eq:single},
  set $H_v$ equal to its single slide and set $K_v=C_v=\varepsilon$.
  The construction is complete at $v$.
\item If $v$ is an endpoint of an edge in case~\eqref{eq:four},
  let $H_v$ consist of its first two slides and $K_v$ of its last
  two slides, in their edge-list order.
\end{itemize}
\item\label{step:extend} \textbf{Extending the initial and final lists.}
If $H_v$ consists of a single required first slide $\slide vu$
and the next slide along that edge is $\slide uv$, append this next
slide to $H_v$ if its occurrence is not already in $H_v$ or $K_v$.
Similarly, if $K_v$ consists of a single required last slide
$\slide uv$ and the preceding slide along that edge is $\slide vu$,
prepend this preceding slide to $K_v$ if its occurrence is not
already in $H_v$ or $K_v$.
\item\label{step:middle} \textbf{Middle list.}
Scan the incident edges in the fixed order, omitting at each edge the
slide occurrences already in $H_v$ or $K_v$. Append the remaining
incoming slides to a list $D_v^{\mathrm{in}}$ and the remaining
outgoing slides to a list $D_v^{\mathrm{out}}$, preserving their
order along each edge.

Starting with the occupancy of $v$ after $H_v$, construct $C_v$ by
taking the first unused slide from $D_v^{\mathrm{in}}$ when $v$ is
empty and from $D_v^{\mathrm{out}}$ when $v$ is occupied, updating
this local occupancy after each entry. Repeat until both lists are
exhausted. Lemma~\ref{lem:vertices} shows that the required next
slide is always available until this occurs.
\end{enumerate}
The resulting vertex list, read from left to right, is
\[
  \sigma_v=H_vC_vK_v.
\]
\end{definition}

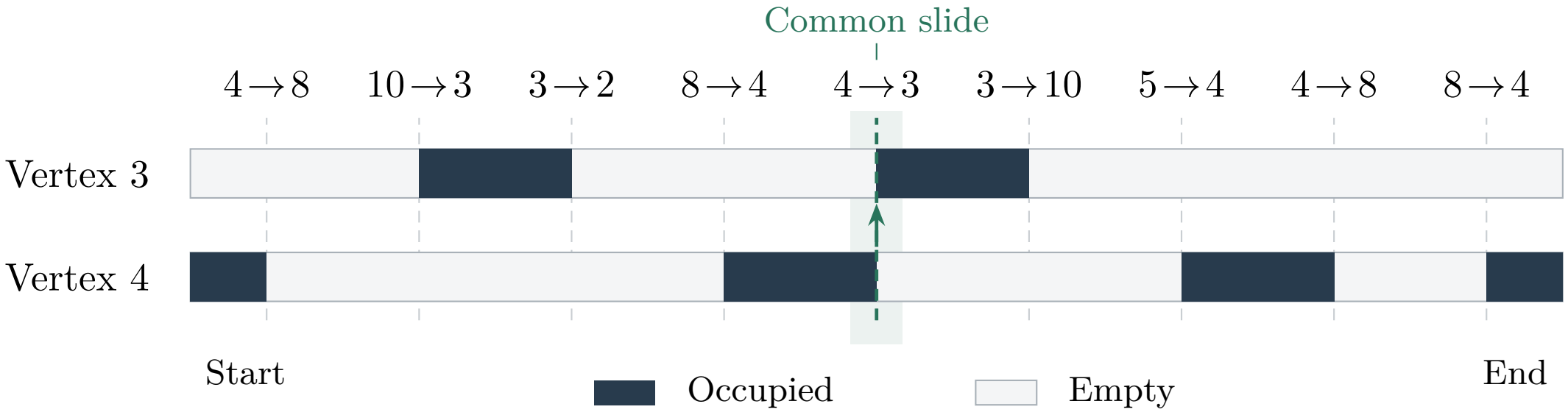
\begin{figure}[htbp]
\centering
\begin{tikzpicture}[x=1.37cm,y=1cm]
  \fill[last!9] (4.33,-.15) rectangle (4.67,1.94);
  \foreach \i/\lab in {1/{\slide48},2/{\slide{10}3},3/{\slide32},4/{\slide84},5/{\slide43},6/{\slide3{10}},7/{\slide54},8/{\slide48},9/{\slide84}}{
    \node[font=\small] at (\i-.5,2.18) {$\lab$};
    \draw[ink!25,densely dashed] (\i-.5,.06)--(\i-.5,1.88);}
  \node[font=\footnotesize,text=last] at (4.5,2.76) {Common slide};
  \draw[last,thin] (4.5,2.55)--(4.5,2.40);
  \foreach \y/\v in {1.38/3,.45/4}{
    \node[anchor=east] at (-.17,\y) {Vertex \(\v\)};
    \draw[fill=ink!5,draw=ink!40] (0,\y-.22) rectangle (9,\y+.22);}
  \foreach \a/\b in {1.5/2.5,4.5/5.5}{\fill[ink] (\a,1.16) rectangle (\b,1.60);}
  \foreach \a/\b in {0/.5,3.5/4.5,6.5/7.5,8.5/9}{\fill[ink] (\a,.23) rectangle (\b,.67);}
  \draw[last,densely dashed,line width=.9pt] (4.5,.06)--(4.5,1.88);
  \draw[-{Stealth[length=2mm]},draw=last,line width=.9pt] (4.5,.72)--(4.5,1.11);
  \node[anchor=north west,font=\footnotesize] at (0,-.16) {Start};
  \node[anchor=north east,font=\footnotesize] at (9,-.16) {End};
  \fill[ink] (2.65,-.70) rectangle (3.05,-.48);
  \node[anchor=west,font=\footnotesize] at (3.16,-.59) {Occupied};
  \draw[draw=ink!40,fill=ink!5] (5.15,-.70) rectangle (5.55,-.48);
  \node[anchor=west,font=\footnotesize] at (5.66,-.59) {Empty};
\end{tikzpicture}
\caption{A compatible merge of $\sigma_3$ and $\sigma_4$. Each dark
interval denotes occupancy. The common slide $4\to3$ is performed
only once, and changes both occupancies. The dark intervals on the two
rows do not overlap. Slides not involving either vertex may be
inserted between the displayed slides.}
\label{fig:merge}
\end{figure}

For example, with increasing neighbor order in the running example,
the edge $4$--$8$ is in the four-slide case. At vertex $4$, the first
and last two slides on this edge form $H_4$ and $K_4$, respectively.
After $H_4$, vertex $4$ is occupied, so the middle list starts with
its remaining outgoing slide $\slide43$ and then uses its remaining
incoming slide $\slide54$. Thus
\[
\begin{aligned}
  H_4&=(\slide48,\slide84),&
  C_4&=(\slide43,\slide54),&
  K_4&=(\slide48,\slide84).
\end{aligned}
\]
At vertex $3$, the matching slides give
$H_3=(\slide{10}3)$ and $K_3=(\slide3{10})$; neither can be extended,
since the other slide on their edge has already been assigned to the
opposite end. The middle list is $C_3=(\slide32,\slide43)$.
Consequently,
\[
\begin{aligned}
  \sigma_3&=(\slide{10}3,\slide32,\slide43,\slide3{10}),\\
  \sigma_4&=(\slide48,\slide84,\slide43,\slide54,\slide48,\slide84).
\end{aligned}
\]
The two lists have exactly one common slide, $\slide43$.
Figure~\ref{fig:merge} shows a compatible merge of these lists.

\begin{lemma}\label{lem:vertices}
For every admissible pair $(M,N)$, Definition~\ref{def:vertex-construction}
gives alternating vertex lists $\sigma_v$ whose restriction to each
incident edge $e$ is $\sigma_e$ and which admit compatible merges at
every edge.
\end{lemma}
\begin{proof}
We establish the three properties separately.

\emph{Alternation.}
In Step~\ref{step:ends}, the initial and final lists are disjoint:
the only possible shared first and last occurrence is the single-slide
case, which is handled separately. The extensions in
Step~\ref{step:extend} also cannot conflict, since the extension of
$H_v$ selects an incoming slide and the extension of $K_v$ an outgoing
slide. Both extensions exclude occurrences already assigned to an end.

If $v$ is initially occupied and not covered by $M$, or is a target
vertex not covered by $N$, admissibility and Lemma~\ref{lem:edges}
imply that every incident edge list is empty. Equation~\eqref{eq:conservation}
then gives $\ind_I(v)=\ind_J(v)$, so the empty vertex list alternates
correctly. If the single-slide case applies, Lemma~\ref{lem:edges}
ensures that this is the entire list at each endpoint, and its
occupancy changes are correct.

For every other vertex, $H_v$ can be performed starting from
$\ind_I(v)$, and $K_v$ can be performed starting from a uniquely
determined occupancy and ending at $\ind_J(v)$. Indeed, a required
first slide is consistent with initial occupancy, and a required last
slide is consistent with final occupancy, by
Definition~\ref{def:matchings}; any pair of opposite slides placed
at an end preserves the occupancy at that end. If an end list is
empty, its occupancy is unchanged.

Let $h_v\in\{0,1\}$ be the occupancy after $H_v$ and let
$t_v\in\{0,1\}$ be the occupancy needed before $K_v$. The correct net
flows of the incident edge lists and~\eqref{eq:conservation} give
\[
  |D_v^{\mathrm{in}}|-|D_v^{\mathrm{out}}|=t_v-h_v,
\]
after subtracting the contributions of $H_v$ and $K_v$ from the
balance at $v$. If $h_v=t_v$, the two lists have equal length and
can be exhausted in pairs, starting in the direction determined
by $h_v$. If $h_v=0$ and $t_v=1$, there is exactly one more incoming
slide; if $h_v=1$ and $t_v=0$, there is exactly one more outgoing
slide. In each case, alternating the two lists as in
Step~\ref{step:middle} exhausts both lists without getting stuck
and leaves $v$ with occupancy $t_v$. Hence $H_vC_vK_v$ is alternating.

\emph{Preservation of the edge lists.}
The occurrences assigned to $H_v$ and $K_v$ form a prefix and a suffix,
respectively, of the edge lists to which they belong. In the ordinary
case, the occurrences left over on any one edge belong to the
one-directional list $W_e$ of~\eqref{eq:preliminary}; the two
exceptional cases leave no unassigned occurrences on their edge.
Thus, all remaining occurrences on each incident edge appear in
exactly one of $D_v^{\mathrm{in}}$ and $D_v^{\mathrm{out}}$, in their
original order. Alternating these two lists preserves both orders,
and consequently preserves the order on each incident edge. Each
occurrence appears exactly once at each endpoint, as required by
Definition~\ref{def:vertices}.

\emph{Compatibility.} Consider adjacent vertices $u,v$. By
Lemma~\ref{lem:merge}, it suffices to rule out an interval in which
one endpoint is occupied and has no slide while the other has a slide.

If there are no common slides and one endpoint remains occupied
throughout with an empty list, that endpoint belongs to $I\cap J$.
It cannot be covered by $M$, since every matching edge has a nonempty
list. By admissibility and Lemma~\ref{lem:edges}, its neighbor also has
an empty list.

Before the first common slide, suppose that $u$ is occupied and has
no preceding slide. Since $u$ is initially occupied and must
participate in a slide, admissibility requires $M$ to cover $u$.
The first common slide must be out of $u$ by alternation, and is the
first slide determined by $M$ at $u$. By Step~\ref{step:ends}, it is first in both
vertex lists. Thus, neither endpoint has a slide in this interval.
The argument after the last common slide is symmetric.

Between successive common slides in the same direction, both endpoints
must change occupancy. For example, between two slides $\slide uv$,
vertex $u$ must receive a token and vertex $v$ must lose a token.
Neither endpoint can remain occupied throughout the interval.

It remains to consider successive common slides in opposite directions,
say $\slide uv$ and $\slide vu$. Immediately after the first slide,
$v$ is occupied and $u$ is empty. Thus, only $v$ can obstruct slides at
$u$.

If the edge has the four slides in~\eqref{eq:four}, the first two and
the last two slides are consecutive in both vertex lists. Between these
two pairs, the endpoint with no other required edge is empty and has
no intervening slides. Hence there is no obstruction.

Otherwise, Lemma~\ref{lem:edges} implies that at least one of the two
opposite slides is required by a matching. If only the first is required, it is the slide recorded by $M$,
and Step~\ref{step:extend} places the second immediately after it in
$H_u$. If only the second is required, it is the slide recorded by $N$,
and Step~\ref{step:extend} places the first immediately before it in
$K_u$. In either case, there is no intervening slide at $u$.

Finally, suppose both slides are required by the matchings. They are
then the first and last slides at both endpoints. If $v$ has no
intervening slide but $u$ does, $v$ has no other required edge whereas
$u$ has another. Moreover, $u\in I\cap J$. These are precisely the
conditions of case~\eqref{eq:four}, in which four slides rather than
two are chosen, a contradiction.

Thus, none of the intervals has the obstruction of Lemma~\ref{lem:merge},
and the lists at adjacent vertices admit compatible merges.
\end{proof}

\begin{proof}[Proof of Theorem~\ref{thm:distance}]
By Lemma~\ref{lem:induced}, every legal sequence from $I$ to $J$ gives
an admissible pair. Conversely, by Lemmas~\ref{lem:vertices}
and~\ref{lem:glue}, the lists associated with every admissible pair can
be combined into a legal sequence. Thus, $J$ is reachable from $I$ if
and only if an admissible pair exists. If no such pair exists, both
sides of~\eqref{eq:distance} are $+\infty$, and there is nothing more to prove.

By~\eqref{eq:length} and Lemma~\ref{lem:lower}, every legal sequence has
length at least
\[
  \sum_{e\in E(T)}f_e+
  2\min_{\substack{(M,N)\\\text{admissible}}}
    \sum_{e\in E(T)}\widehat q_e(M,N).
\]
Conversely, if an admissible pair exists, choose one minimizing the sum.
By Lemmas~\ref{lem:vertices} and~\ref{lem:glue}, its lists can be
combined into a legal sequence whose length equals this expression.
This proves~\eqref{eq:distance}.

Let $S$ now be a shortest sequence, with induced matchings $M,N$ and
$q_e$ backward slides along each edge. By~\eqref{eq:length},
\eqref{eq:distance}, and Lemma~\ref{lem:lower},
\[
\begin{aligned}
  \min_{\substack{(M',N')\\\text{admissible}}}
    \sum_e\widehat q_e(M',N')
  &\leq \sum_e\widehat q_e(M,N)\\
  &\leq \sum_e q_e\\
  &=\min_{\substack{(M',N')\\\text{admissible}}}
    \sum_e\widehat q_e(M',N').
\end{aligned}
\]
Thus, equality holds throughout. Lemma~\ref{lem:lower} implies that
the list of slides along every edge in $S$ has form~\eqref{eq:order}.
Consequently, every edge has at most two backward slides, and
by~\eqref{eq:global},
\[
  \sum_e q_e=\sum_e\widehat q_e(M,N)\leq 2k.
\]
This completes the proof.
\end{proof}

\section{Algorithms}\label{sec:algorithms}

By Theorem~\ref{thm:distance}, computing the distance reduces to finding
admissible matchings that minimize the total number of backward slides.
We first show how to find such matchings in linear time and then how to
combine the associated lists into a shortest sequence.

\subsection{Computing optimal matchings}\label{sec:optimize}

For each edge $e$, there are four possible membership states $(i,j)$,
where $i=1$ if $e\in M$ and $i=0$ otherwise, and $j=1$ if $e\in N$
and $j=0$ otherwise. We associate a cost $c_e^{ij}$ with each state,
representing the number of backward slides in the final list $\sigma_e$
when $e$ has this state. A state that would violate the endpoint
requirements of Definition~\ref{def:matchings} is assigned cost
$+\infty$.

The key observation is that for any state with finite cost, this cost
is determined by $I,J$, the net flows, and the state itself. Indeed,
the preliminary list depends only on this information. Both exceptions
in Definition~\ref{def:edges} occur only in state $(1,1)$, in which
no other incident edge can belong to either matching. In that state,
any other incident edge is required exactly when its net flow is nonzero.
Thus, the costs can be computed before choosing the matchings.

The optimization problem from Theorem~\ref{thm:distance} can now be
written as
\[
  \min_{(M,N)\,\text{admissible}}
  \sum_{e\in E(T)} c_e^{\ind_M(e),\ind_N(e)}.
\]
Here the indicator notation is applied to sets of edges. The objective
is a sum of local costs, and the constraints on the two matchings
and on admissibility are local as well. We use monadic second-order
(MSO) optimization to solve this problem in linear time.

\begin{lemma}\label{lem:optimize}
In $O(n)$ time, we can compute all net flows and find an admissible
pair $(M,N)$ minimizing
\[
  \sum_{e\in E(T)}\widehat q_e(M,N),
\]
or determine that no admissible pair exists.
\end{lemma}
\begin{proof}
We use the optimization theorem of Arnborg, Lagergren, and
Seese~\cite[Theorem 5.6]{arnborg1991easy}, which allows us to minimize a
fixed linear combination of the cardinalities of free set variables of
a monadic second-order (MSO) formula in linear time in the uniform-cost
model on finitely labeled graphs of bounded treewidth, given a tree
decomposition of bounded width.

\emph{Computing the edge costs.} Root $T$ and compute, in a bottom-up
traversal, the sum of $\ind_J-\ind_I$ over each subtree. By
Definition~\ref{def:flow}, for every nonroot vertex $v$, the sum over its subtree gives
the net flow from its parent into $v$. This takes $O(n)$ time. For
zero-flow edges choose the forward direction from parent to child,
and keep these choices fixed.

For each edge, we compute the four costs $c_e^{ij}$ introduced above. A membership
requiring an endpoint in $I$ or $J$ that does not exist is forbidden by
Definition~\ref{def:matchings}.

The lists of Definition~\ref{def:edges} depend on other incident edges
only in the two exceptional cases. In both cases, the edge belongs to
$M\cap N$. Since $M,N$ are matchings, no other incident edge belongs to
either matching. Hence, by Definition~\ref{def:admissible}, another
incident edge is required if and only if its net flow is nonzero.

After counting the incident edges of nonzero net flow at each vertex,
we can therefore determine which case of Definition~\ref{def:edges}
applies in constant time. The values of $a_e$ and $b_e$ for a given
membership state are obtained from $A_e$ and $B_e$ in constant time.
For each allowed state $(i,j)$, the cost is
\[
  c_e^{ij}=\begin{cases}
    0, & \text{in case~\eqref{eq:single}},\\
    2, & \text{in case~\eqref{eq:four}},\\
    \max\{b_e,a_e-f_e\}, & \text{otherwise}.
  \end{cases}
\]
The last expression follows from Lemma~\ref{lem:count}. Hence each cost
is computed without explicitly constructing an edge list.

Thus, the four values for each edge can be computed in $O(n)$ total
time. Each value belongs to $\{0,1,2\}$ or corresponds to a forbidden
membership. This holds even for memberships that do not extend to an
admissible pair: Lemma~\ref{lem:count} bounds the ordinary counts by two,
and the exceptional lists have at most two backward slides.

\emph{MSO formulation.} Subdivide each edge of $T$ once to obtain its
incidence graph. This allows us to represent sets of edges of $T$ as
sets of vertices of the incidence graph.

Label the original vertices by their membership in $I,J$, and label
each vertex representing an edge by whether its net flow is nonzero
and by its four possible numbers of backward slides. We also distinguish
the original vertices from those representing edges. The labels belong
to a fixed finite set.

We use four free set variables $M,N,Q_1,Q_2$, restricted to vertices
representing edges. The sets $M,N$ represent the two matchings, while
$Q_1,Q_2$ represent the edges whose lists contain exactly one and exactly
two backward slides, respectively.

\begin{samepage}
We impose the following conditions, expressed here in terms of $T$:
\begin{enumerate}
\item $M,N$ satisfy Definition~\ref{def:matchings}.
\item $(M,N)$ is admissible according to Definition~\ref{def:admissible}.
\item For every edge $e$, its membership in $M,N$ selects a nonforbidden
  value from its label. The edge belongs to $Q_1$ if and only if this
  value is one, and to $Q_2$ if and only if it is two.
\end{enumerate}
\end{samepage}
These conditions are expressible in first-order logic once the four
sets are given. In particular, incidence in $T$ is represented by
adjacency in the incidence graph, and two original vertices are
adjacent in $T$ if and only if they have a common neighbor in the
incidence graph. The third condition is expressible by a finite number
of implications, since there are only finitely many possible labels.

Thus, the MSO formula is fixed and independent of $n$. By the third
condition,
\[
  |Q_1|+2|Q_2|
  =\sum_{e\in E(T)}c_e^{\ind_M(e),\ind_N(e)}
  =\sum_{e\in E(T)}\widehat q_e(M,N).
\]
Minimizing the left-hand side therefore gives the desired minimum.

The incidence graph is itself a tree on $2n-1$ vertices. A tree
decomposition of width at most one can be obtained in linear time.
Hence, the optimization theorem applies.

\emph{Recovering the matchings.} In the finite-state tree-automaton
implementation of the optimization theorem, each state at each node of
the decomposition stores a minimum value. By also storing the choices
attaining these minima, an optimizing assignment to the four sets can
be recovered by backtracking through the decomposition.

The formula and the width are fixed, so the number of states and
choices per node is constant. The decomposition can be represented as
a binary tree of linear size, and the contribution of each edge vertex
is counted exactly once. We break ties in a fixed order. Optimization
and recovery therefore take $O(n)$ time.

If no satisfying assignment exists, there is no admissible pair.
Otherwise, the recovered sets $M,N$ form an admissible pair minimizing
the required sum.
\end{proof}

By Lemma~\ref{lem:optimize} and Theorem~\ref{thm:distance}, we can
compute $\dist(I,J)$ in $O(n)$ time. It remains to show how to output a
shortest sequence from the minimizing matchings.

\subsection{Representing the lists}\label{sec:representation}

The vertex lists of Definition~\ref{def:vertex-construction} may
contain quadratically many slide occurrences in total. Explicitly
constructing them would therefore not give an output-sensitive
algorithm with linear preprocessing time. Instead, we exploit the
decompositions $\tau_e=A_eW_eB_e$ and $\sigma_v=H_vC_vK_v$.
For an ordinary edge list, the middle list $W_e$ consists of repeated
slides in a single direction and can be stored by its length and
direction. At a vertex, the two end lists contain at most two slides
each, and the middle list is generated by alternating two ordered
lists of incoming and outgoing slides.

The recursive algorithm in Section~\ref{sec:realize} needs to inspect
only the next two remaining occurrences at any vertex and to remove
the first when it is performed. We represent the lists implicitly
with exactly these operations in mind.

\begin{definition}[Compact representation]\label{def:compact}
A representation of a family of vertex lists is \emph{compact} if it
consists of $O(n)$ records of constant size and supports the following
operations at any vertex in constant time:
\begin{itemize}
\item Reading the first two remaining slides, indicating if either is
  absent.
\item Removing the first remaining slide.
\end{itemize}
Each slide is returned with its identity and direction. Removal affects
only the list at the given vertex.
\end{definition}

\begin{lemma}\label{lem:compact}
Given the net flows and an admissible pair $(M,N)$, a compact
representation of the vertex lists of
Definition~\ref{def:vertex-construction} can be constructed in $O(n)$ time.
\end{lemma}
\nopagebreak[4]
\begin{proof}
For an ordinary edge list $\sigma_e=\tau_e$, we store $A_e$ and $B_e$
explicitly and represent $W_e$ by its length $|r_e|$ and direction
(as specified in~\eqref{eq:preliminary}). In the two exceptional cases
of Definition~\ref{def:edges}, we store the at most four slides
explicitly. After counting the incident edges
of nonzero net flow at each vertex, we can determine which case of
Definition~\ref{def:edges} applies and construct the representation in
constant time per edge, as in Lemma~\ref{lem:optimize}.

Steps~\ref{step:ends} and~\ref{step:extend} of
Definition~\ref{def:vertex-construction} construct $H_v$ and $K_v$,
which contain at most two occurrences each. We store these two lists
explicitly. Their identities can be determined from the first and last
two positions of the corresponding edge lists, without expanding them.

For the middle list $C_v$, we store the lists $D_v^{\mathrm{in}}$ and
$D_v^{\mathrm{out}}$ from Step~\ref{step:middle} as lists of records,
rather than as lists of individual slide occurrences.
By Lemma~\ref{lem:edges}, the remaining slides along any incident edge
have the same direction, since all slides in the four-slide exception
have already been placed.

For each incident edge contributing remaining slides, we store its
identity, the direction of the slides, their first position in the edge
list, and their number. These slides occupy consecutive positions in
that edge list. The records are stored in the order of the incident
edges used in Definition~\ref{def:vertex-construction}.

There is at most one such record per edge at each endpoint, giving at
most $2(n-1)$ middle records in total. Together with the explicitly
stored slides at the ends of the vertex lists, they can be constructed
in $O(n)$ time by inspecting the incident edges of each vertex. All
counts and positions along a single edge are $O(n)$, by
$f_e\leq k$ and Lemma~\ref{lem:edges}.

To access the remaining slides at $v$, we maintain its current
occupancy, positions in $H_v$ and $K_v$, and a position in each of
its two lists of middle records (a record and an offset within it).
While $H_v$ is nonempty, the next slide is taken from $H_v$.
Once $H_v$ is exhausted, we generate $C_v$ by taking the next slide
from the records of $D_v^{\mathrm{in}}$ if $v$ is empty and from
$D_v^{\mathrm{out}}$ if it is occupied. By Lemma~\ref{lem:vertices},
the alternation exhausts both lists of records; we then return the
remaining slides of $K_v$. If all three parts are exhausted, the
vertex list has no remaining slide.

Removing a slide updates the occupancy and advances the corresponding
position, moving to the next record when necessary. Empty records are
not stored. Each such operation takes constant time.

To read the second remaining slide without removing the first, we copy
the current occupancy and positions, simulate the removal of the first
slide on this copy, and read the next slide. Since the records
themselves remain unchanged, only a constant amount of information is
copied.

Thus, the representation satisfies Definition~\ref{def:compact} and can
be constructed in $O(n)$ time.
\end{proof}

\subsection{Combining the lists efficiently}\label{sec:realize}

Lemma~\ref{lem:glue} establishes that compatible vertex lists can be
combined into a legal sequence. Its proof gives an existence argument,
but repeatedly interleaving long lists would be too expensive. We
instead choose a specific compatible merge on each edge and output a
sequence that respects these merges, without storing them explicitly.

\paragraph{Choosing the local orders.}
Root the tree at an arbitrary vertex. On every parent--child edge
$vz$, with parent $v$, choose the compatible merge from the proof of
Lemma~\ref{lem:merge} in which the complete pairs of slides into and
out of $v$ precede the complete pairs at $z$ in each interval.
In a nonempty interval, the initial slide out of an occupied endpoint,
if any, still comes first, and the final unpaired slide into an endpoint,
if any, still comes last. Common slides separate the intervals.
Lemma~\ref{lem:glue} guarantees that these choices can be realized
simultaneously by a legal sequence.

\paragraph{Deriving the scheduling rules.}
During the construction, remove each performed occurrence from both
of its endpoint lists. The \emph{pending slide at $v$} is the first
remaining occurrence in its vertex list, when that list is nonempty.
We assign each slide to the parent endpoint of its edge for execution.
Before executing a pending slide at $v$, we need to ensure that it
is also next in every chosen merge involving its endpoints.

Suppose the pending slide at $v$ is next in the chosen merge on its
parent edge (or $v$ is the root). The remaining constraints are on its
child edges. Let $w$ be the child involved in the pending slide, if any.
If $w$ exists, the pending slide is the next common slide on $vw$.
All remaining slides at $w$ before that common slide must be performed
first; then $w$ itself must be prepared for the common slide.

For each other child $z$, the chosen order on $vz$ gives the following
rules:
\begin{itemize}
\item If the pending slide is out of $v$, no preparation of $z$ is
  needed: $z$ is empty, and the pending slide precedes the next slide
  at $z$ in the chosen merge.
\item If the pending slide is into $v$ and the following slide is
  from $v$ to $z$, the pending slide is the final unpaired slide
  into $v$ in the current interval on $vz$. All remaining slides
  at $z$ before the next common slide must therefore be performed
  first. If the pending slide is the last slide at $v$, the same rule
  applies to every child other than $w$, and their lists must be
  exhausted before the pending slide.
\item Otherwise, a pending slide into $v$ and its following slide
  out of $v$ form a complete pair within the current interval on
  $vz$. By our choice of merge, this pair precedes all remaining
  complete pairs at $z$. Only an initial slide out of an occupied
  $z$, if necessary, must precede the pending slide at $v$.
\end{itemize}
To implement these rules without scanning every child before each
slide into $v$, we maintain a list of occupied children at each vertex.
The pending slide and the following slide identify the children that
may need to perform an entire interval; the list of occupied children
identifies the others that must first be vacated.

We implement the scheduling rules using three mutually recursive
procedures. \textsc{Drain}($v$) executes successive pending slides
at $v$ until its list is exhausted or the pending slide is on the
parent edge. \textsc{Prepare}($v$) makes the pending slide ready
without executing it, by processing the necessary slides in child
subtrees. \textsc{Execute}($v$) prepares and then performs the pending
slide, removing it from both endpoint lists. It is called only when
the pending slide is on a child edge of $v$.

\begin{lemma}\label{lem:realize}
Given a compact representation of alternating vertex lists on an
$n$-vertex tree that admit compatible merges at every edge, we can
output a legal sequence preserving these lists in deterministic
$O(n+\ell)$ time, where $\ell$ is the number of distinct slide
occurrences.
\end{lemma}
\begin{proof}
We use the chosen merges and scheduling rules above. Throughout the
algorithm, we maintain the invariant that the sequence output so far,
when restricted to the slides in any vertex list or any chosen merge,
is a prefix of that list or merge.

\emph{Algorithm.} The following pseudocode implements the three
procedures. Here, the next slide at a vertex means its pending slide,
and the following slide means the second remaining occurrence, if any.

\begin{center}
\begin{minipage}{.96\linewidth}
\small\hrule\medskip
\textsc{Drain}($v$)\par
\hspace*{1em}While $v$ has a remaining slide and its next slide does not involve its parent:\par
\hspace*{2em}\textsc{Execute}($v$).\par
\medskip
\textsc{Prepare}($v$)\par
\hspace*{1em}Let $w$ be the child involved in the next slide at $v$, if any.\par
\hspace*{1em}If $w$ exists, \textsc{Drain}($w$).\par
\hspace*{1em}If the next slide is into $v$:\par
\hspace*{2em}If it is the last slide at $v$, \textsc{Drain} every child other than $w$.\par
\hspace*{2em}Otherwise:\par
\hspace*{3em}If the following slide out of $v$ goes to a child $z\ne w$, \textsc{Drain}($z$).\par
\hspace*{3em}While an occupied child $z\ne w$ exists, \textsc{Execute}($z$).\par
\hspace*{1em}If $w$ exists, \textsc{Prepare}($w$).\par
\medskip
\textsc{Execute}($v$)\par
\hspace*{1em}\textsc{Prepare}($v$).\par
\hspace*{1em}Output the next slide at $v$; remove it from both endpoint lists\par
\hspace*{1em}and update their occupancies.\par
\medskip\hrule
\end{minipage}
\end{center}
Call \textsc{Drain} at every vertex in parent-before-child order. The
root has no parent, and if $w$ does not exist, no child is excluded in
\textsc{Prepare}. A call to \textsc{Execute}($v$) is made only when the
next slide does not involve the parent of $v$. A slide on the parent
edge is executed from the parent instead.

\emph{Correctness.} We now justify the scheduling rules and prove that
the procedures preserve the invariant, by induction on subtree height.
Suppose the invariant holds and the next slide at $v$ is next in the
chosen merge on its parent edge, if $v$ has a parent.
Under this assumption, we show that \textsc{Prepare}($v$) makes the
pending slide next in every merge involving $v$ and, if the slide
involves a child, in every merge involving that child. It does so
without performing the pending slide and preserves the invariant.
In particular, \textsc{Execute}($v$), when called for a slide not on
its parent edge, can then perform the pending slide.

First, suppose the pending slide involves a child $w$. This slide is
the next common slide of the lists at $v$ and $w$. Since no slide at
$v$ precedes it in the remaining merge, all slides preceding it belong
to $w$. Thus, \textsc{Drain}($w$) can perform these slides in order,
with each recursive execution satisfying the induction hypothesis.
When \textsc{Drain}($w$) terminates, the pending slide is next at both
$v$ and $w$ and in their chosen merge.

Now consider a child $z$ not involved in the pending slide. We
distinguish three cases.

\emph{Case 1: The pending slide is out of $v$.} Since $v$ is occupied,
$z$ is empty. By the construction of the chosen merge on $vz$, the
slide out of $v$ precedes any further slide at $z$. No preparation of
$z$ is needed.

\emph{Case 2: The pending slide is into $v$, and the following slide
out of $v$ goes to $z$.} The pending slide is the last slide at $v$
in the interval preceding the next common slide on $vz$. The chosen
merge places all remaining slides at $z$ in this interval before the
pending slide into $v$. Consequently, \textsc{Drain}($z$) can perform
these slides, stopping at the next common slide.

The same reasoning applies when the pending slide is the last slide
at $v$. In this case, there are no further common slides with any
child other than $w$, so the remaining slides at every such child
must precede the last slide into $v$. Calling \textsc{Drain} at each
of these children exhausts its list.

\emph{Case 3: The pending slide is into $v$ and neither of the
conditions in Case 2 holds.} The pending slide and the following slide
out of $v$ form a complete pair within the current interval of the
chosen merge on $vz$. If $z$ is occupied, it must perform a slide out
before this pair can begin. Such a slide exists within the interval,
since otherwise the merge would not be compatible. It does not involve
the parent edge of $z$ and is next in the chosen merge. Hence
\textsc{Execute}($z$) can perform it by the induction hypothesis.

Once $z$ is empty, the priority given to the parent in the chosen merge
ensures that the pair at $v$ precedes any further slides at $z$. No
further preparation of $z$ is needed. This explains the loop over
occupied children in \textsc{Prepare}.

All recursive executions considered so far take place within child
subtrees without performing a slide involving $v$. By induction, they
preserve the invariant. Moreover, preparing one child does not change
the lists or occupancies in another child's subtree. Thus, preparation
of a child cannot invalidate the preparation of another.

Finally, if the pending slide involves a child $w$, it is now next in
the chosen merge on $vw$. By the induction hypothesis,
\textsc{Prepare}($w$) makes this slide next in every merge involving
$w$, without performing it. Every recursive call involving a different
vertex descends the tree, and every iteration of a loop performs a
slide. Since the lists are finite, the preparation terminates.

The pending slide is now next in the vertex list at $v$ and in every
merge involving $v$, including the parent merge by assumption. If its
other endpoint is a child, the slide is also next in that child's list
and all its merges. This proves the claimed property of
\textsc{Prepare}.

A call to \textsc{Execute}($v$) performs only a slide involving a child
of $v$. The slide is therefore next in both endpoint lists and in every
chosen merge involving either endpoint. Performing the slide and
removing it from both lists preserves the invariant. In particular,
its source is occupied, its destination is empty, and the resulting
occupied vertices remain independent. This completes the induction,
including the case of a leaf, which has no children to prepare.

Initially, the output is empty, so the invariant holds. At the root,
there is no parent merge to consider, and \textsc{Drain} exhausts its
list. When the traversal reaches another vertex, the list at its
parent has already been exhausted. All their common slides have
therefore been performed. The remaining slides in the chosen merge
on the parent edge belong only to the current vertex, so each call to
\textsc{Execute} satisfies the induction hypothesis.
Consequently, the traversal exhausts every vertex list. Since the
lists are alternating, the final occupied vertices are exactly those
of $J$.

\emph{Running time.} Rooting the tree and constructing its lists of
children and parent pointers takes $O(n)$ time. These pointers allow
us to identify the parent or child involved in a slide in constant
time. By Definition~\ref{def:compact}, reading the next two slides
and removing the next slide take constant time.

At each vertex, maintain a doubly linked list of its occupied children,
with an entry available for each child. When a slide changes the
occupancy of a vertex, its parent's list, if any, can be updated in
constant time. An occupied child other than $w$ can be found by
inspecting at most the first two entries.

Each call to \textsc{Execute} outputs one distinct slide in addition
to any slides output by recursive calls. Every slide is prepared once
at each of its endpoints, giving $2\ell$ calls to \textsc{Prepare}.
Every iteration of a loop in \textsc{Drain} or the occupied-child loop
in \textsc{Prepare} calls \textsc{Execute} and therefore accounts for
a distinct output slide. Apart from scanning all children, each
preparation requires only a constant number of additional operations
and calls to \textsc{Drain}.

A complete scan of the children is needed only before the last slide
into a vertex, so each parent--child edge is inspected at most once
in these scans. Their total cost is $O(n)$. Including the $n$ outer
calls to \textsc{Drain}, the total time is $O(n+\ell)$. Fixing the
root, traversal order, and occupied-child list update rule makes the
algorithm deterministic.
\end{proof}

\paragraph{The running example.}
Root the tree in Figure~\ref{fig:example} at vertex 1 and order the
incident edges by increasing neighbor number. The first slide at
vertex 1 is $\slide21$. Preparing this slide requires $\slide32$,
which in turn requires $\slide{10}3$. Before the latter slide can be
performed, vertex 4 must be vacated by $\slide48$. The algorithm
outputs the following fourteen slides, read from left to right in
each row:
\[
\begin{gathered}
 \slide48,\quad\slide{10}3,\quad\slide32,\quad\slide21,\\
 \slide84,\quad\slide43,\quad\slide3{10},\\
 \slide95,\quad\slide54,\quad\slide48,\\
 \slide76,\quad\slide65,\quad\slide59,\quad\slide84.
\end{gathered}
\]
The four slides along $4$--$8$ leave vertex 8 empty during the two
slides along horizontal edges involving vertex 4. The final slide
into vertex 4 takes place after the last slide out of vertex 5.

\begin{proof}[Proof of Theorem~\ref{thm:main}]
By Lemma~\ref{lem:optimize}, we can compute all net flows and find a
minimizing admissible pair $(M,N)$, or determine that no such pair
exists, in $O(n)$ time. In the latter case,
Theorem~\ref{thm:distance} gives $\dist(I,J)=+\infty$. Otherwise,
\[
 \dist(I,J)=\sum_{e\in E(T)}f_e+
 2\sum_{e\in E(T)}\widehat q_e(M,N),
\]
which can be evaluated in $O(n)$ time using the edge costs computed in
Lemma~\ref{lem:optimize}.

Let $L=\dist(I,J)$ be finite. By Lemma~\ref{lem:compact}, we construct
a compact representation of the vertex lists in $O(n)$ time.
Lemma~\ref{lem:vertices} guarantees that these lists are alternating
and admit compatible merges at every edge. Lemma~\ref{lem:realize}
therefore outputs a legal sequence preserving these lists in
deterministic $O(n+L)$ time. The sequence has length $L$ by
Theorem~\ref{thm:distance} and is therefore shortest.
\end{proof}

\section*{Use of AI}
We used OpenAI's GPT-6 Astra to study shortest token sliding sequences
on trees. We began with continuous models of token motion and used
GPT-6 Astra to implement and compare sequences obtained from different continuous models with shortest discrete 
sequences on small trees. Examples in which a token had to move aside
and later return helped us investigate which edges require crossings
beyond their net flow. 
We also used the model to draft and revise the text and
figures. We take full
responsibility for the content of this paper.

\begingroup
\small
\let\originalthebibliography\thebibliography
\renewcommand{\thebibliography}[1]{%
  \originalthebibliography{#1}%
  \setlength{\itemsep}{0pt}\setlength{\parsep}{0pt}}
\bibliographystyle{plainurl}
\bibliography{refs}
\endgroup

\end{document}